\documentclass[aps,prl,reprint,floatfix,amsmath,amssymb,superscriptaddress]{revtex4-2}
\usepackage[T1]{fontenc}
\usepackage{graphicx,booktabs,hyperref,bm}
\hypersetup{hidelinks,pdftitle={Precision Spectroscopy of Molecular Hydrogen Ions: Radiative Corrections beyond Atomic Scaling},
 pdfauthor={Andrzej Czarnecki and Mariusz Puchalski}}
\newcommand{\dd}{\mathrm{d}}

\newcommand{\ASeventyHPublication}{44.35(2)}

\newcommand{\BSixtyHCentral}{-116.77}

\newcommand{\RecommendedFtwo}{204(41)}
\newcommand{\RecommendedFfive}{421(85)}
\newcommand{\RecommendedFnine}{655(143)}

\begin{document}
\title{Precision Spectroscopy of Molecular Hydrogen Ions:\texorpdfstring{\\}{ }
Radiative Corrections beyond Atomic Scaling}
\author{Andrzej Czarnecki}
\affiliation{Department of Physics, University of Alberta, Edmonton, Alberta T6G 2E1, Canada}
\author{Mariusz Puchalski}
\affiliation{Faculty of Chemistry, Adam Mickiewicz University, Uniwersytetu Pozna\'nskiego 8, 61-614 Pozna\'n, Poland}
\date{December 12, 2026}
\begin{abstract}
  Nuclear-to-electron mass ratios can be determined precisely from
  molecular hydrogen ion spectra. Interpreting these spectra requires
  challenging quantum electrodynamics (QED) in the field of two nuclei.  We determine the largest theoretical unknown, the nonlogarithmic one- and two-loop molecular
  contributions of order $m\alpha^8$.  For the five measured
  transitions, we estimate that the uncertainty from one- and two-loop
  radiative terms is reduced roughly 25-fold, to below the
  experimental uncertainties.  Predictions for the H$_2^+$
  $(v,N)=(1,0)\to(3,2)$ and HD$^+$ $(0,3)\to(9,3)$ transitions shift
  by $+\RecommendedFtwo$ and $+\RecommendedFnine$ Hz,
  respectively. The latter shift exceeds the 450~Hz experimental
  uncertainty.
\end{abstract}
\maketitle

\emph{Introduction.---}
A molecular hydrogen ion  H$_2^+$ is held together by a single electron shared
between two nuclei. Rotations and vibrations make its spectrum much more sensitive to
nuclear masses than the electronic spectra of hydrogenlike ions.
However, until now, the theory of  H$_2^+$ has lagged behind the knowledge of  H-like ions. 
Recent spectroscopy has reached a precision
at which unknown radiative corrections limited the determination of nuclear-to-electron mass ratios. 

Here, we combine multi-loop Feynman diagrams and variational calculations to determine
molecular corrections previously only estimated from atomic hydrogen.
Since many transitions with various sensitivities to  the masses and QED  can be measured, molecular ions provide mass ratios as well as test bound-state QED. In addition to H$_2^+$  \cite{Schenkel2024,Alighanbari2025}, also its isotopic varieties (isotopologues) such as HD$^+$ \cite{Alighanbari2020,Patra2020,Kortunov2021,Alighanbari2023}
are experimentally accessible.

H$_2^+$ has no permanent
electric dipole moment, so its low-lying rovibrational states are
long-lived and some electric-field shifts are suppressed. Features as
narrow as 6~Hz have been observed in a 124~THz H$_2^+$ transition; its
spin-averaged frequency is measured to  8 parts per trillion.
A fractional change in $m_e/m_p$ changes the frequency by
0.44 times as much when other constants are fixed
\cite{Schenkel2024,Alighanbari2025}. In atomic hydrogen, at fixed
Rydberg constant, the same fractional change shifts an electronic
transition frequency, to leading order, by only
$m_e/(m_p+m_e)\simeq 5.4\times10^{-4}$ times as much in magnitude,
about 800 times less.

\begin{table}[t]
\caption{Radiative updates $\Delta\nu$ and estimated remaining
radiative uncertainties $u_{\rm rad}$ for five measured spin-averaged
transitions, in Hz. Equation~(\ref{eq:replacement}) gives the updates
relative to the predictions of Ref.~\cite{KorobovKarr2021}.
Equation~(\ref{eq:uncertainty}) gives $u_{\rm rad}$. The previous QED
uncertainty estimates $u_{\rm QED}^{\rm old}$ and the experimental
uncertainties $u_{\rm exp}$ are from Ref.~\cite{KarrEtAl2025}.}
\label{tab:lines}
\small
\setlength{\tabcolsep}{3.1pt}
\begin{ruledtabular}
\begin{tabular}{lrrrr}
Transition $(v,N)$ & $\Delta\nu$ & $u_{\rm rad}$ & $u_{\rm QED}^{\rm old}$ & $u_{\rm exp}$ \\
\hline
HD$^+$ $(0,0)\to(0,1)$ & $+3.0$ & 0.7 & 19 & 15 \\
HD$^+$ $(0,0)\to(1,1)$ & $+98$ & 19 & 490 & 150 \\
HD$^+$ $(0,0)\to(5,1)$ & $+421$ & 85 & 2100 & 600 \\
HD$^+$ $(0,3)\to(9,3)$ & $+655$ & 143 & 3200 & 450 \\
H$_2^+$ $(1,0)\to(3,2)$ & $+204$ & 41 & 1000 & 950 \\
\end{tabular}

\end{ruledtabular}
\end{table}

The H$_2^+$ measurement, together with the calculated spectrum and
other constants, yielded a mass ratio with 2.3 times smaller uncertainty
than the CODATA 2018 value \cite{Alighanbari2025,KarrEtAl2025}. That
earlier determination relied on cyclotron-frequency mass measurements
and bound-electron spin precession in Penning traps
\cite{Heisse2017,Sturm2014}. The methods probe different observables,
but both require QED. The later CODATA 2022 value, which includes
HD$^+$ spectroscopy, has a 1.4 times smaller uncertainty than the
H$_2^+$ result \cite{Alighanbari2025,CODATA2022}.
For the five measured transitions considered below, however, previous
QED uncertainty estimates exceed the experimental uncertainties
\cite{KarrEtAl2025}. Further experimental progress is anticipated with
quantum control of individual H$_2^+$ ions \cite{Holzapfel2025}.

The molecular QED calculation is harder than its atomic counterpart:
the electron responds to two nuclei whose separation changes as they
vibrate. The contributions calculated here require the electronic
radiative response at fixed separations, averaged over nuclear motion.
The previous QED uncertainty was dominated by estimates of higher-order
one- and two-loop radiative remainders. An important part comes from the
nonlogarithmic corrections of order
$m\alpha^8$, where $m$ is the electron mass and $\alpha$ is the
fine-structure constant \cite{KorobovHilicoKarr2017,KorobovKarr2021}.
They have been estimated from hydrogen by scaling the atomic results
with the electron density at the nuclei. In hydrogen, leading contact
shifts of $nS$ levels scale as $1/n^3$, so suitable combinations of
levels cancel them. Molecular contact terms can likewise be canceled
using their state-dependent densities at the nuclei. But molecular
radiative corrections also depend on the shape of the density near the
nuclei and on propagation in the field of both nuclei. These terms do
not in general share the contact-density scaling.

We calculate the missing molecular contributions to the one-loop
self-energy coefficient $A_{70}$ and the two-loop coefficient $B_{60}$.
They are substantial. For the measured H$_2^+$ transition
$(v,N)=(1,0)\to(3,2)$, which we call $f_2$, the one-loop contribution
beyond density scaling is $+160.86$ Hz. The two-loop contribution,
including an additional two-center light-by-light term, is $-153.01$
Hz. They reduce the magnitudes of their respective scaled atomic terms
by 17.8\% and 20.2\%, yet leave a sum of only $+7.85$ Hz. A similar
cancellation occurs for the measured HD$^+$ $(0,0)\to(5,1)$
transition, denoted by $f_5$. Here $v$ and $N$ are the vibrational and
rotational quantum numbers. The cancellation is transition dependent
and cannot be assumed in general.

To update predictions for measured frequencies, we combine these
molecular contributions with a revised hydrogen two-loop
remainder from our separate calculation of the hydrogen Lamb shift
\cite{Bpriv}. Relative to the reference prescription specified below,
the shifts are $+\RecommendedFtwo$ Hz for $f_2$ and
$+\RecommendedFfive$ Hz for $f_5$. For the HD$^+$
$(0,3)\to(9,3)$ transition, $f_9$, the shift is
$+\RecommendedFnine$ Hz. For $f_9$, $+617$ Hz comes from the revised
atomic input and $+38$ Hz from the molecular corrections. The combined
shift exceeds the experimental uncertainty of 450~Hz.

The fixed-nuclei nonlogarithmic one- and two-loop molecular terms of
order $m\alpha^8$, previously estimated by atomic scaling, are now
calculated explicitly. For $f_2$, the earlier QED uncertainty scale was
1000~Hz, comparable to the 950~Hz experimental uncertainty; our
estimate for the remaining radiative uncertainty is 41~Hz. This
contributes about $8\times10^{-13}$ to the fractional uncertainty of
$m_p/m_e$, with other constants fixed, about twenty times less than the
CODATA 2022 uncertainty. For $f_9$, the corresponding frequency
uncertainties are 3200, 450, and 143~Hz. The new estimates depend on
the assumed size of higher-order terms and do not include all other
theoretical uncertainties. The estimated remaining radiative uncertainty
is below experiment for all five measured transitions in
Table~\ref{tab:lines}. This reduces a barrier to using their full mass
sensitivity.

The electronic functions calculated at fixed internuclear distance are
common to H$_2^+$, HD$^+$, and D$_2^+$. We provide their rovibrational
averages for 288 levels ($v=0,\ldots,15$ and $N=0,\ldots,5$), so that
an update for a transition between these levels can be found by
subtracting the lower-level result from the upper-level result. We also
determine the hydrogen one-loop coefficient
$A_{70}^{H}(1S)$. Derivations, numerical tests, and tables of level
shifts are given in the Supplemental Material (SM)
\cite{SupplementalMaterial}.

\emph{Deviation from atomic density scaling.---}
We first hold the nuclei at a distance $R$ and consider the
$1s\sigma_g$ ground electronic state, with normalized wavefunction
$\phi_R$ and energy $E_R$. In atomic units,
$H_R=p^2/2+V_R$, where $V_R=-1/r_A-1/r_B$ and
$\mathbf r_a=\mathbf r-\mathbf R_a$ ($a=A,B$).
Put $\mathcal D=\nabla^2 V_R=4\pi(\delta_A+\delta_B)$, with
$\delta_a=\delta^{(3)}(\mathbf r_a)$. We define the contact weight
$w$ and the departure from density scaling $\Delta X$ by
\begin{equation}
 w(R)=\frac{1}{4}\langle\mathcal D\rangle_R,\qquad
 \Delta X(R)=X(R)-w(R)X^{H}(1S),
 \label{eq:subtraction}
\end{equation}
where $X^{H}(1S)$ is the corresponding hydrogen ground-state quantity.
Thus $w=1$ for hydrogen $1S$. We use the same regularization of
singular matrix elements in the molecular and atomic calculations.
The reduced resolvent is $G'=Q(E_R-H_R)^{-1}Q$, with
$Q=1-|\phi_R\rangle\langle\phi_R|$.

The nonlogarithmic electronic radiative corrections at order
$m\alpha^8$ are
\begin{align}
 \delta E_1(R)&=\frac{\alpha^6E_h}{\pi}
 \bigl[w(R)A_{70}^{H}(1S)+\Delta\mathcal A_{70}(R)\bigr],
 \nonumber\\
 \delta E_2(R)&=\frac{\alpha^6E_h}{\pi^2}
 \bigl[w(R)B_{60}^{H}(1S)+\Delta b_L(R)+C_{\rm rm}(R)\bigr].
 \label{eq:electronic}
\end{align}
Here $E_h$ is the Hartree energy. The one-loop term is the
self-energy; the two-loop term also includes vacuum polarization
and light-by-light scattering. An additional two-center contribution
to the latter is treated separately below. We suppress the dependence
on $R$ where it is unambiguous.

\emph{One-loop molecular coefficient.---}
The molecular one-loop correction contains an iteration of the
self-energy contact interaction with the spin-independent Breit--Pauli
Hamiltonian, as well as two local terms. With
$A_{50}^{\rm SE}=\pi(139/32-2\ln2)$, the result is
\begin{align}
 \Delta\mathcal A_{70}
 &=\frac{A_{50}^{\rm SE}}{16}\Delta(M_1-M_2)
   +c_E X_E+c_P Y_P,\nonumber\\
 c_E&=\frac{\pi}{9}(33\ln2-76),\qquad
 c_P=\frac{\pi}{72}(295-36\ln2).
 \label{eq:A70}
\end{align}
Here $M_1=\langle\mathcal D G'\mathcal D\rangle$,
$M_2=\operatorname{Re}\langle\mathcal D G'p^4\rangle$,
and the two local functions are
$X_E=w(\varepsilon+1/2)$ and $Y_P=\pi\sum_a|\mathbf b_a|^2$,
where $\varepsilon=E_R+1/R$.
The term $\mathbf b_a\cdot\mathbf r_a$ is the leading $l=1$
contribution to the wavefunction about nucleus $a$; it describes
the anisotropy induced by the other nucleus.
Equivalently, $X_E=\Delta M_4/16$ and
$Y_P=(\Delta M_4+\Delta M_6)/8$, with
$M_4=\langle\{p^2,\mathcal D\}\rangle$ and
$M_6=\langle\nabla^2\mathcal D\rangle$.

The local terms have a simple interpretation. Let
$\overline{\rho}_a(r)$ be the spherical average of the electron
density about nucleus $a$, with $\rho_a=\overline{\rho}_a(0)
=|\phi_R(\mathbf R_a)|^2$. Even when their contact densities agree,
the molecular and scaled hydrogen $1S$ densities first differ at
quadratic order:
\begin{align}
 \overline{\rho}_a(r)-\rho_a e^{-2r}
 &=\frac{r^2}{3}
 \left[-2(\varepsilon+\tfrac12)\rho_a
 +|\mathbf b_a|^2\right]+O(r^3).
 \label{eq:localdensity}
\end{align}
The bracket, summed over both nuclei and multiplied by $\pi$, is
$-2X_E+Y_P$. The correction therefore probes the shape of the
density near the nuclei, not just its value at the nuclei.

To obtain the local terms in Eq.~(\ref{eq:A70}), we expand the hard
two-Coulomb amplitude in the external energy and momenta. After
subtracting reducible contributions, we use the bound-state equation
of motion to reduce the derivative contact operators. This extends
the effective-operator approach of
Refs.~\cite{KorobovHilicoKarr2013,JentschuraCzarneckiPachucki2005}.
The logarithmic term at the same order is proportional to the contact
density: $\Delta\mathcal A_{71}=0$ at fixed $R$, with
$A_{71}^{H}=A_{50}^{\rm SE}/2$ \cite{Karshenboim1997}.

We verified the coefficient $c_P$ using two Dirac-matrix
reductions and different orders of integration, including
the threshold contribution in the energy contour.
For hydrogenic $nP$ states, our result predicts the
fine-structure centroid
$\overline A_{70}(nP)=c_P(n^2-1)/(3n^2)$.
For the $2P$ centroid, this gives 2.946, consistent with
2.960(10) obtained from published all-order calculations for
$Z=1$--5 \cite{JMS2001PValidation} when the calculated
double-logarithmic coefficient $A_{82}$ is held fixed.
The SM gives the fit and its dependence on higher binding terms.

All three terms in $\Delta\mathcal A_{70}$ vanish at dissociation.
For $f_2$, they contribute $+318.68$, $-106.10$, and $-51.72$ Hz,
respectively.

\emph{Two-loop molecular coefficient.---}
At two loops, the low-energy contribution is the density-subtracted
two-loop Bethe logarithm $\Delta b_L$
\cite{PachuckiJentschura2003,JentschuraCzarneckiPachucki2005}.
Let $\Delta\mathcal H(k,s)$ denote the difference between
the molecular and density-scaled hydrogen kernels after
subtraction of their constant large-energy limits, and
$C(k)$ the corresponding one-photon contact response.
With $\eta(k)=1/(1+k)$, we obtain
\begin{align}
 \Delta b_L&=\frac49\int_0^\infty\!\dd k
 \int_0^\infty\!\dd s\,
 \bigl[\Delta\mathcal H(k,s)-C(k)\eta(s)\nonumber\\
 &\hspace{35mm}-C(s)\eta(k)+D_N\eta(k)\eta(s)\bigr],
 \label{eq:BL}
\end{align}
where the photon energies $k$ and $s$ are expressed in Hartrees
and $D_N=\Delta M_1/4+\Delta M_6/8$.
The subtractions remove the logarithmic large-energy terms. The last
term corrects their overlap. In the same finite-part convention, the
remaining operator contribution is
\begin{equation}
 C_{\rm rm}=c_N\Delta N+\sum_{j=1}^6 c_j^{\rm op}\Delta M_j
       +\tfrac14(C_a I_s+C_b\Delta M_5).
 \label{eq:RM}
\end{equation}
Here
$\Delta N=(2/3)\int_0^\infty[C(k)-D_N\eta(k)]\dd k$
and $I_s=\Delta\langle r_A^{-4}+r_B^{-4}\rangle$.
The spin-averaged second-order spin--orbit term involves
$M_3=\sum_{\mu=1}^3\langle Y_\mu|G'|Y_\mu\rangle$,
where $\mathbf Y=(\nabla V_R\times\mathbf p)\phi_R$.
We also define $M_5=\langle(\nabla V_R)^2\rangle$.
Unlike $I_s$, the matrix element $\Delta M_5$ includes
the cross term between the electric fields of the two nuclei.

At fixed $R$, hard subgraphs localized at either nucleus have the
same matching coefficients as in hydrogen. For the mixed hard--soft
terms, we retain the external-momentum dependence of the lower-order
kernels in their convolution with the molecular field. The SM gives
the matched external-field NRQED operators, their coefficients, and
the regularized matrix elements needed for Eq.~(\ref{eq:RM})
\cite{JentschuraCzarneckiPachucki2005,Bpriv}.

The electric field of the other nucleus gives an additional,
explicitly two-center contribution to the nuclear light-by-light operator
\cite{Szafron2019},
\begin{equation}
 F_{\rm o}=\frac{C_a}{4}
 \left[-\frac{4}{R^2}\frac{\dd E_R}{\dd R}
       +\frac{2}{R^4}\right],
 \qquad C_a=-\frac{59\pi^2}{1152}.
 \label{eq:other}
\end{equation}
We include this contribution in the transition shifts, but keep it
separate from $B_{60}$ as defined in Eq.~(\ref{eq:electronic}).

\begin{figure*}[t]
\centering
\includegraphics[width=\textwidth]{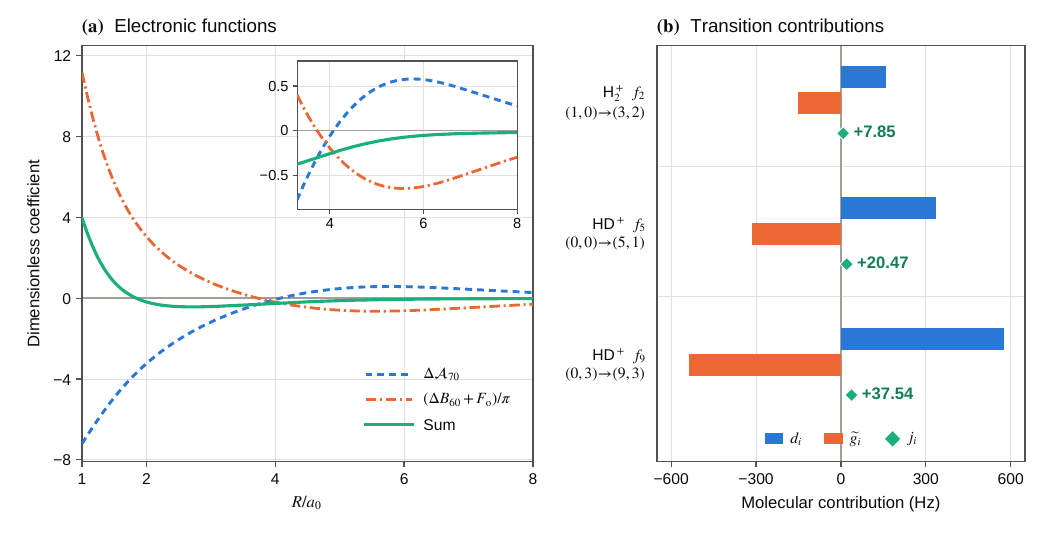}
\caption{Molecular radiative contributions beyond atomic density scaling.
(a) One-loop function $\Delta\mathcal A_{70}$, two-loop function
$(\Delta B_{60}+F_{\rm o})/\pi$, and their sum, with
$\Delta B_{60}=\Delta b_L+C_{\rm rm}$. The common energy prefactor
is $\alpha^6E_h/\pi$. The inset magnifies the region
$3.3\le R/a_0\le8$. (b) The corresponding one-loop ($d_i$) and
two-loop ($\widetilde g_i$) shifts of three transition frequencies.
Diamonds show their sum $j_i$ in Hz. The full updates in
Table~\ref{tab:lines} also include the revised atomic input.}
\label{fig:joint}
\end{figure*}

\emph{Numerical calculations.---}
We expand the electronic wavefunction and response functions in
two-center basis sets in prolate spheroidal coordinates, with the
Coulomb cusps imposed explicitly. We calculate
$\Delta\mathcal A_{70}$, $\Delta b_L$, and $C_{\rm rm}$ on a common
grid of 67 internuclear distances from $0.25a_0$ to $32a_0$.
To assess numerical accuracy, we vary the basis size, quadrature,
interpolation, and treatment of the high-energy photon-integral tails.
At $R=2a_0$, we obtain $\Delta\mathcal A_{70}=-3.23598$,
$\Delta b_L=9.02739$, and $C_{\rm rm}=0.53160$.
For the five measured transitions, the estimated numerical
uncertainties in the molecular radiative contributions
are below 0.5 Hz.
The SM gives the numerical methods and convergence tests.

\emph{Rovibrational shifts.---}
We obtain the reduced radial wavefunctions $u_{vN}$ from the
Born--Oppenheimer potential $E_R+1/R$, the diagonal adiabatic
correction \cite{Korobov2018}, and the centrifugal term, using the
nuclear reduced mass of each isotopologue. The wavefunctions are
normalized in $\dd R$. For transition $i$, define
$K_i=|u_{\rm upper}|^2-|u_{\rm lower}|^2$. The transition
contributions are
\begin{align}
 c_i&=K_B\int K_iw\,\dd R,\qquad s_i=\pi c_i,\nonumber\\
 d_i&=\pi K_B\int K_i\Delta\mathcal A_{70}\,\dd R,\nonumber\\
 \widetilde g_i&=K_B\int K_i(\Delta b_L+C_{\rm rm}+F_{\rm o})\,\dd R,
 \label{eq:projections}
\end{align}
where $K_B=\alpha^6E_h/(\pi^2h)=100.66935$ Hz.
The molecular sum is $j_i=d_i+\widetilde g_i$. With the atomic terms,
the corresponding fixed-order shift is
$c_i(\pi A_{70}^{H}+B_{60}^{H})+j_i$.
Figure~\ref{fig:joint} shows how the electronic functions and their
rovibrational averages combine.

For $f_5$, the reductions in the magnitudes of the density-scaled
one- and two-loop terms are 18.2\% and 20.4\%, respectively.
The sums $j_i$ shown in Fig.~\ref{fig:joint} are only 5--7\%
of the corresponding one-loop molecular terms for $f_2$, $f_5$, and $f_9$;
the analogous atomic ratio
$|\pi A_{70}^{H}+B_{60}^{H}|/|\pi A_{70}^{H}|$ is about 16\%.

The cancellation is not universal: the two electronic functions are
not proportional. They have opposite signs at $R=2a_0$, but are both
negative at $R=4a_0$. For the pure rotational transition
$(0,0)\to(0,1)$ in HD$^+$, their sum is $j_{\rm rot}=-0.574$ Hz.

\emph{Frequency updates and radiative uncertainty.---}
To express the results as updates to existing predictions, we retain
the hydrogen self-energy remainder containing terms of order
$m\alpha^8$ and higher,
\begin{equation}
 C_{8+}^{H}=A_{71}^{H}L_\alpha+A_{70}^{H}+R_{H,>8},
\end{equation}
where $L_\alpha=\ln\alpha^{-2}$ and
$C_{8+}^{H}\simeq86.8684$ \cite{CODATA2022}.
For an infinitely heavy point nucleus, our low-charge Coulomb-gauge
calculations give $A_{70}^{H}(1S)=\ASeventyHPublication$. We use the
potential-expansion method of Ref.~\cite{YerokhinHarmanKeitel2025};
our result agrees with the earlier estimate 44.4
\cite{KorobovHilicoKarr2017}. The SM outlines the extraction and
its numerical uncertainty. At fixed $C_{8+}^{H}$, changing
$A_{70}^{H}$ changes only its partition with $R_{H,>8}$; it does not
change the transition frequencies.

For the two-loop term, our separate hydrogen calculation supplies
$B_{60}^{H}=\BSixtyHCentral(10)$ and the revised remainder at the
physical value of $\alpha$ \cite{Bpriv}. In the convention of
Ref.~\cite{KorobovKarr2021}, the effective change of the atomic
two-loop remainder is $\delta G_{\rm eff}=-30.2(1.2)$ (SM). The
resulting frequency update is
\begin{equation}
 \Delta\nu_i=c_i\delta G_{\rm eff}+d_i+\widetilde g_i.
 \label{eq:replacement}
\end{equation}
For the vibrational transitions tabulated in the SM, about 95\% of the
net update comes from the atomic term $c_i\delta G_{\rm eff}$, because
the molecular contributions largely cancel. The revised atomic self-energy remainder at physical $\alpha$,
$-106.54(85)$ \cite{Bpriv}, is consistent with the all-order
extrapolation $-104.1(3.8)$ \cite{YHK2024}. Both include higher binding
orders beyond $B_{60}$.

To use Eq.~(\ref{eq:replacement}), evaluate the prediction of
Ref.~\cite{KorobovKarr2021} with the fundamental constants, contact
densities, and atomic one-loop input specified in the SM. Add
$\Delta\nu_i$ and retain the other contributions of that theory.
A change of the atomic one-loop input instead adds
$s_i\delta C_{8+}^{H}$. The separate three-loop term determined by
$C_{50}$ \cite{Cpriv} is absent from the reference and from
$\Delta\nu_i$; it adds $+5.7$ and $+11.7$ Hz to $f_2$ and $f_5$,
respectively, if not already included. Recent three-body calculations
\cite{KorobovKarrZhong2025,ZhongEtAl2026} also revise the
$m\alpha^6$ term of the HD$^+$ $(0,0)\to(1,1)$ transition by about
$-1.4$ kHz, with an estimated uncertainty of 35 Hz for the revised
term. This lower-order change is separate from $\Delta\nu_i$.

For a transition between two tabulated levels of the same ion,
$\Delta\nu_i$ is also the upper-minus-lower difference of the
\texttt{T\_update\_Hz} entries in the accompanying CSV file. These
are spin-averaged updates, not complete transition frequencies.

We estimate the remaining one-loop molecular contribution using the
hydrogen ratio $|R_{H,>8}/A_{70}^{H}|\simeq0.072$. This assumes a
comparable fractional departure from density scaling at higher binding
orders. For the two-loop molecular remainder, we adopt a factor of
$0.25$, about 3.5 times the logarithmic expansion parameter
$\alpha L_\alpha\simeq0.072$. We assign the atomic two-loop remainder
an uncertainty of $1.2$ in its dimensionless coefficient. Combining
these estimates with the numerical allowance $u_{{\rm num},i}$ in
quadrature gives
\begin{equation}
 u_{{\rm rad},i}=\sqrt{(0.072d_i)^2+
 (0.25\widetilde g_i)^2+(1.2c_i)^2+u_{{\rm num},i}^2}.
 \label{eq:uncertainty}
\end{equation}
For the pure rotational transition, the first term under the
square root is replaced by $(0.26\,\mathrm{Hz})^2$ (SM).
We assume no further cancellation between loop orders.
For $f_2$, the one-loop molecular, two-loop molecular, atomic, and
numerical scales are 11.6, 38.3, 7.8, and 0.3~Hz, respectively.
The 41~Hz estimate is therefore dominated by the allowance for
higher-order two-loop molecular terms.

Explicit higher-order calculations help assess these estimates. At
fixed $R$, the leading logarithmic coefficients satisfy
$\Delta\mathcal A_{83}=\Delta B_{72}=0$. The molecular one-loop
double logarithm, combined with its nuclear-motion iteration,
contributes $+8.1$ and $+16.1$ Hz to $f_2$ and $f_5$, respectively.
The calculated subsets of the next-order two-loop terms give $+9.0$
and $+17.1$ Hz. These checks inform the uncertainty estimates; they
are not added as further frequency shifts. The SM gives the checks and
the componentwise budgets.

The reduced uncertainty in Table~\ref{tab:lines} concerns the
radiative remainder. A separate limitation is the adiabatic
$m\alpha^7$ term, with an estimated uncertainty of 0.1 kHz for the
pure vibrational HD$^+$ $(0,0)\to(1,0)$ transition
\cite{KorobovKarr2021}. A nonadiabatic calculation is needed to test
that estimate.

\emph{Conclusion.---}
The radiative correction to a molecule cannot in general be obtained
from hydrogen and the contact density alone. The small combined
molecular shifts of the measured vibrational lines result from
cancellations between sizable one- and two-loop terms. A mass
determination must still include the other theoretical and constant
uncertainties.

For a new transition, its uncertainty must be estimated from its signed
contributions; the level uncertainties are correlated. In a combined
adjustment of fundamental constants \cite{KarrEtAl2025}, the atomic
two-loop remainder is a shared input with sensitivities $c_i$. If
$u_G=1.2$ is treated as a standard uncertainty, its contribution to the
covariance of transitions $i$ and $j$ is $u_G^2c_ic_j$.
Equation~(\ref{eq:uncertainty}) gives molecular uncertainty scales,
but not their correlations.

\begin{acknowledgments}
\emph{Acknowledgments}---This work was supported by the Natural
Sciences and Engineering Research Council of Canada (NSERC)
and the National Science Centre, Poland
(Grant No.~2019/34/E/ST4/00451).
We gratefully acknowledge computational resources provided by
the Polish PLGrid infrastructure (Lem at WCSS and Helios at
Cyfronet) under grants PLG/2026/020320, PLG/2026/020239,
and PLG/2026/020306, the Pozna\'n Supercomputing and Networking
Center (PCSS) through a computing grant, as well as Calcul
Qu\'ebec and the Digital Research Alliance of Canada.
\end{acknowledgments}

\noindent\parbox[t]{\columnwidth}{\emph{Data availability}---The numerical tables are provided as accompanying CSV files~\cite{SupplementalMaterial}.}\par

\noindent\emph{Conflicts of interest}---The authors declare no conflicts of interest.

\noindent\emph{AI Use Disclosure}---Under the authors' direction and review, AI tools
(OpenAI's GPT 6 and 6.2; Anthropic's Claude Opus 5.5 and Fable 5.2)
were used to assist with theoretical and computational work and manuscript preparation.

\end{document}


\begin{center}
{\large\bfseries Supplemental Material}\\[3pt]
{\large Precision Spectroscopy of Molecular Hydrogen Ions:\\ Radiative Corrections beyond Atomic Scaling}\\[6pt]
Andrzej Czarnecki and Mariusz Puchalski\\[3pt]
{\small 12 December 2026}
\end{center}
\section{Definitions and conventions}
\label{sm:conventions}
We give the electronic coefficients and their use in radiative updates of
spin-averaged transitions of H$_2^+$, HD$^+$, and D$_2^+$.
The electronic problem has two stationary unit point charges at a fixed
positive separation $R/a_0$ and the normalized $1s\sigma_g$ ground state:
\begin{equation}
 H_R=\frac{p^2}{2}+V_R,\qquad V_R=-\frac1{r_A}-\frac1{r_B},\qquad
 H_R\phi_R=E_R\phi_R,\qquad \varepsilon=E_R+\frac1R.
 \label{sm:H}
\end{equation}
Atomic units are used in electronic matrix elements. $E_R$ excludes the
nuclear repulsion; $\varepsilon$ includes it. Nuclear motion is introduced
by the radial projection in Sec.~\ref{sm:lines}. The electronic coefficients
are nonrecoil quantities; this radial model is specified separately from
relativistic, radiative-recoil, and full nonadiabatic corrections.

Define the contact operator, scalar weight, and relative functional by
\begin{equation}
 \mathcal D=\nabla^2V_R=4\pi(\delta_A+\delta_B),\qquad
 w=\frac14\langle\mathcal D\rangle_R=\pi\sum_a|\phi_R(\mathbf R_a)|^2,
 \qquad \Delta X=X_R-wX_{\rm H}(1S).
 \label{sm:delta}
\end{equation}
The infinite-mass hydrogen reference has $w_{\rm H}=1$.
For singular quantities, $\Delta$ acts on the entire regulated matrix
element, product, or normalized iteration, before the finite part is
taken. With a common spherical core or dimensional regulator, retain the
contact ratio $w_b=d_{R,b}/d_{{\rm H},b}$ or $w_d$ until subtraction is
complete. This ratio is held fixed in a response defining $X$.

Put $A=H_R-E_R$, $P=|\phi_R\rangle\langle\phi_R|$, and $Q=1-P$.
The static reduced resolvent is $G'=-QA^{-1}Q$, whereas a photon resolvent
$R_k=(A+k)^{-1}$ retains $P/k$. Their distinction fixes the signs and
normalization terms. The common static operator basis is
\begin{align}
 M_1&=\langle\mathcal DG'\mathcal D\rangle,&
 M_2&=\operatorname{Re}\langle\mathcal DG'p^4\rangle,&
 M_3&=\sum_{\mu=1}^3\langle Y_\mu|G'|Y_\mu\rangle,\nonumber\\
 M_4&=\langle\{p^2,\mathcal D\}\rangle,&
 M_5&=\langle(\nabla V_R)^2\rangle,&
 M_6&=\langle\nabla^2\mathcal D\rangle,
 \quad \mathbf Y=(\nabla V_R\!\times\!\mathbf p)\phi_R .
 \label{sm:operators}
\end{align}
There is no extra factor of two in $M_2$ or of one half in $M_4$.
$M_3$ is the spin trace $\tfrac12\operatorname{tr}_s$ of two spin--orbit
insertions; a single spin insertion has zero trace.

The fixed-order nonlogarithmic electronic functions are
\begin{align}
 \delta E_1(R)&=\frac{\alpha^6E_h}{\pi}
       [wA_{70}^{\rm H}+\Delta\mathcal A_{70}(R)],\nonumber\\
 \delta E_2(R)&=\frac{\alpha^6E_h}{\pi^2}
       [wB_{60}^{\rm H}+\Delta b_L(R)+C_{\rm rm}(R)].
 \label{sm:electronic}
\end{align}
The one-loop coefficient denotes self-energy (SE). The two-loop sum includes
SESE and the vacuum-polarization (VP) and light-by-light (LbL) classes listed
in Sec.~\ref{sm:two-loop}. The additional other-nucleus LbL term $F_{\rm o}$
is included in every tabulated level and transition update, separately from
the definition of $B_{60}$. The frequency factors are
\begin{equation}
 K_B=\frac{\alpha^6E_h}{\pi^2h}=100.66934927863056\ {\rm Hz},\qquad
 K_A=\pi K_B,
 \label{sm:units}
\end{equation}
using $\alpha=0.0072973525643$ and $E_h/h=6579683920499900$ Hz.
The symbol $N$ labels rotation only in $(v,N)$; $\Delta N(R)$ below is an
electronic contact response. All level and line tables report radiative
\emph{updates} to the reference specified in Sec.~\ref{sm:lines}.

\begin{figure}[htbp]
 \centering
 \includegraphics[width=0.88\linewidth]{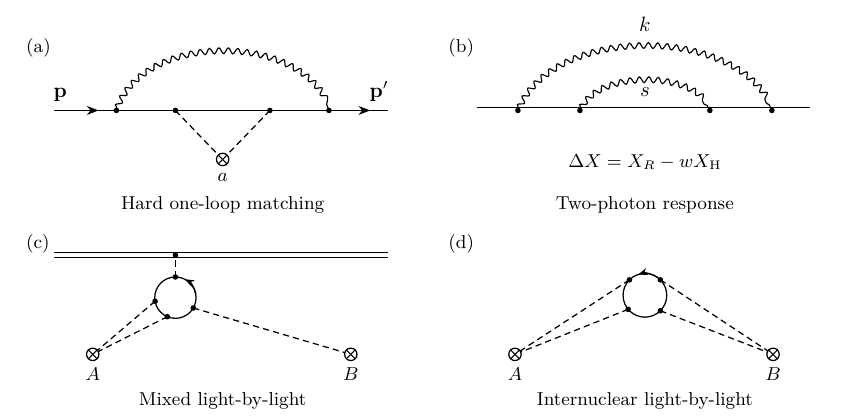}
 \caption{Representative topologies illustrating contributions beyond
 atomic density scaling. (a) One of the four orderings ($RCCR$) of the
 hard one-loop two-Coulomb amplitude. Matching their sum after the
 reducible subtraction gives $c_E,c_P$ (Sec.~\ref{sm:one-loop}).
 (b) A two-photon self-energy topology with photon energies $k,s$.
 The subtraction $\Delta X=X_R-wX_{\rm H}$ is applied to the full
 functional, including reduced-resolvent, normalization and seagull
 terms and the edge and corner subtractions of Eq.~\eqref{sm:bL}, not
 to this topology alone. (c), (d) The mixed and internuclear
 Coulomb attachments of the nuclear light-by-light loop. The sum,
 including the required interchange of nuclei, gives the two terms
 of $F_{\rm o}$ in Eq.~\eqref{sm:Fo}. A single horizontal electron line
 denotes the hard amplitude; double lines denote propagation in the
 external two-center field. Wavy lines are radiative photons, dashed
 lines Coulomb photons, and crossed circles static nuclear sources.
 These are representative diagrams, not an exhaustive diagram set.}
 \label{sm:fig-matching}
\end{figure}
\FloatBarrier

\section{One-loop self-energy: local coefficients and atomic tests}
\label{sm:one-loop}

We consider the spin-scalar, nonrecoil self-energy at fixed $R>0$.
After the common atomic contact subtraction, its coefficient is
\begin{equation}
 \Delta\mathcal A_{70}=I+c_E X_E+c_PY_P,\qquad
 I=\frac{A_{50}^{\rm SE}}{16}\Delta(M_1-M_2),\qquad
 A_{50}^{\rm SE}=\pi\left(\frac{139}{32}-2\ln2\right).
 \label{sm:a70-result}
\end{equation}
Here $M_1=\langle\mathcal D G'\mathcal D\rangle$ and
$M_2=\operatorname{Re}\langle\mathcal D G'p^4\rangle$.
The factor in $I$ follows by including both orders of the normalized
iteration of $h_B=(\mathcal D-p^4)/8$ and
$h_{{\rm SE},6}=A_{50}^{\rm SE}\mathcal D/(4\pi)$:
$2\operatorname{Re}\langle h_BG'h_{{\rm SE},6}\rangle
=A_{50}^{\rm SE}(M_1-M_2)/(16\pi)$.

\paragraph{Local invariants.}
Near either nucleus,
$V=-1/r+W_a+O(r)$, $W_a=-1/R$, and
$\varepsilon=E_R-W_a=E_R+1/R$.
The Schr\"odinger equation gives
\begin{align}
 \phi_R(\mathbf R_a+\mathbf r)
 &=u_a\left[1-r+\frac{1-\varepsilon}{3}r^2\right]
 +(\mathbf b_a\!\cdot\!\mathbf r)(1-r/2)
 +T_{a,ij}r_ir_j+O(r^3),\qquad T_{a,ii}=0,\nonumber\\
 \overline\rho_a(r)-|u_a|^2e^{-2r}
 &=\frac{r^2}{3}\left[-2(\varepsilon+\tfrac12)|u_a|^2
                          +|\mathbf b_a|^2\right]+O(r^3).
 \label{sm:a70-cusp}
\end{align}
Thus $\mathbf b_a$ is the regular $l=1$ amplitude, rather than a
derivative of the full cusped orbital. The two surviving local scalars are
\begin{equation}
 X_E=w(\varepsilon+\tfrac12),\qquad Y_P=\pi\sum_a|\mathbf b_a|^2,
 \qquad \Delta M_4=16X_E,\qquad \Delta M_6=-16X_E+8Y_P,
 \label{sm:a70-locals}
\end{equation}
where $M_4=\langle\{p^2,\mathcal D\}\rangle$ and
$M_6=\langle\nabla^2\mathcal D\rangle$.
The anticommutator has no factor $1/2$.
These identities follow by applying $p^2\phi=2(E_R-V)\phi$
to the commonly regulated contact and subtracting the atomic cusp.

\paragraph{Hard two-Coulomb amplitude.}
For this paragraph set $\hbar=c=m=1$ and
$g^{\mu\nu}=\operatorname{diag}(1,-1,-1,-1)$.
Let $S(r)=(\not r+1)/(r^2-1+i0)$,
$P=(1+\eta,\mathbf p)$, and $P'=(1+\eta,\mathbf p')$;
$\eta$ and the external momenta are differentiated independently.
The normalized external spinor, through the required order, is
$\mathcal U(\mathbf p)=(1-p^2/8,\boldsymbol\sigma\cdot\mathbf p/2)^{\mathsf T}
+O(p^3)$, with $\overline{\mathcal U}=\mathcal U^\dagger\gamma^0$.
Put $A'=S(P'+k)$, $A=S(P+k)$,
$B=S(1+\eta+k^0,\mathbf q+\mathbf k)$, and
$R_q=S(1+\eta,\mathbf q)$.
The four linked placements of radiative ($R$) and Coulomb ($C$)
vertices are generated by
\begin{align}
 \mathcal Q&=\sum_{\mu=0}^3g_{\mu\mu}
 [\gamma^\mu A'\gamma^0+\gamma^0R_q\gamma^\mu]
 B[\gamma^0A\gamma^\mu+\gamma^\mu R_q\gamma^0],\nonumber\\
 F&=\frac{\tfrac12\operatorname{tr}_2[
       \overline{\mathcal U}(\mathbf p')\mathcal Q\mathcal U(\mathbf p)]}
      {(\mathbf q-\mathbf p')^2(\mathbf q-\mathbf p)^2},\qquad
 F_0=F|_0,\quad F_E=\partial_\eta F|_0,\quad
 F_+=\frac16\sum_i\partial_{p_i}^2F|_0,\quad
 F_\times=\frac13\sum_i\partial_{p'_i}\partial_{p_i}F|_0.
 \label{sm:a70-kernel}
\end{align}
Every derivative acts on propagators, Coulomb denominators, and external
spinors. Matrix products precede the spin trace, retaining scalar
products of spin-dependent vertices. With the radiative photon factor
$1/(k^2+i0)$ and the integration measures, these projections determine
\begin{equation}
 K_{\rm loc}=4\pi\alpha(Z\alpha)^2
 [C+C_E\mathcal E+C_+(p'^2+p^2)+C_\times\mathbf p'\!\cdot\!\mathbf p] .
 \label{sm:a70-hard-kernel}
\end{equation}
Here $\mathcal E=\eta=P^0-1=P'^0-1$ is the off-shell energy
measured from the electron rest energy in this threshold expansion.
The same-side placements $RRCC,CCRR$ have scaleless local hard
projections. Their potential regions and the corresponding on-shell
counterterm contributions remain assigned to the normalized iteration.
The contact amplitude and its energy derivative follow
Eqs.~(5)--(7) and (33) of Ref.~\cite{PachuckiPuchalski2017}.
In particular, its $C'=-659/256+\ln2$ equals the sum of $C_E$
in Table~\ref{sm:a70-orderings}; the momentum projections below
complete the physical combinations $c_E$ and $c_P$.

For an explicit scalar reduction define
$D_1=\mathbf k^2-(k^0)^2$, $D_2=D_1-2k^0$,
$D_3=D_2+q^2+2\mathbf k\cdot\mathbf q$.
The identities $k^0=(D_1-D_2)/2$ and
$\mathbf k\cdot\mathbf q=(D_3-D_2-q^2)/2$ reduce the numerator to
\begin{align}
 J_{abch}^{(d)}&=\int\frac{\dd^{d+1}k}{i\pi^{(d+1)/2}}
                  \int\frac{\dd^dq}{(2\pi)^d}
 \frac{1}{D_1^aD_2^bD_3^c(q^2)^h},\nonumber\\
 &=\frac{\Gamma(d/2-h)}{(4\pi)^{d/2}\Gamma(a)\Gamma(b)\Gamma(c)\Gamma(d/2)}
 \int_0^\infty\!\dd x\,\dd y\,\dd z\,
 \frac{x^{a-1}y^{b-1}z^{c-1}[z(x+y)]^{h-d/2}}
 {(x+y+z)^{h+1/2}}
 e^{-(y+z)^2/(x+y+z)} .
 \label{sm:a70-master}
\end{align}
Analytic continuation defines the finite parts. The photon contributes
$-1/D_1$. Useful normalization checks are
$J_{1111}^{(3)}=\ln2/2$, $J_{1211}^{(3)}=-3/32$, and
$J_{1121}^{(3)}=-1/32$.
Numerator cancellations of the photon must be retained: a remaining
mixed electron propagator can still provide a scale. The required
master family is regular at $d=3$, so evanescent trace terms do not
change these finite projections.

\begin{table}[htbp]
\centering\small
\caption{The four linked hard orderings, before the full equation-of-motion
reduction. $C_+$ is projected on the incoming momentum.}
\label{sm:a70-orderings}
\setlength{\tabcolsep}{6pt}
\begin{tabular}{@{}lcccc@{}}
\toprule
Ordering & $C$ & $C_E$ & $C_+$ & $C_\times$\\
\midrule
$RCCR$ & $-55/64-\ln2/2$ & $201/64+\ln2$
 & $-9709/9216-\ln2/48$ & $-6143/4608-\ln2/8$\\
$RCRC$ & $425/256$ & $-2103/512$ & $1997/6144$ & $6965/3072$\\
$CRCR$ & $425/256$ & $-2103/512$ & $8227/6144$ & $6965/3072$\\
$CRRC$ & $-11/8$ & $5/2$ & $-95/192$ & $-209/96$\\
\midrule
Sum & $139/128-\ln2/2$ & $-659/256+\ln2$
 & $1067/9216-\ln2/48$ & $295/288-\ln2/8$\\
\bottomrule
\end{tabular}
\end{table}

\paragraph{Physical coefficients and finite matching.}
The invariant energy direction is $C_S=C_E+4C_+$.
In the bound field, use
$\{E-H,\delta_a\}=2E\delta_a-\{p^2/2,\delta_a\}-\{V,\delta_a\}$;
its regular part replaces $E$ by $E-W_a$.
The resulting coefficients are
\begin{equation}
 c_E=4\pi(C_E+4C_+)=\frac{\pi}{9}(33\ln2-76),\qquad
 c_P=4\pi C_\times=\frac{\pi}{72}(295-36\ln2).
 \label{sm:a70-coefficients}
\end{equation}
Two Dirac-matrix reductions give identical scalar numerators, separately
for each ordering. An independent integration order performs the Coulomb
convolution first, starting from
$4\pi\int\dd^3q/[(2\pi)^3q^2((\mathbf q+\mathbf k)^2+M^2)]
=\arctan(\sqrt{\mathbf k^2}/M)/\sqrt{\mathbf k^2}$,
where $k^0=iW$, $M^2=W^2-2iW$, $\operatorname{Re}M>0$.
At threshold the Feynman prescription adds the finite origin residue
to the Wick-axis finite part. For $C_\times$, each part is
$295/576-\ln2/16$; their sum gives Table~\ref{sm:a70-orderings}.
The origin term must not be discarded. Longitudinal photon terms,
reduced with the Ward identity, leave both $C_\times$ and $C_E+4C_+$
unchanged.

This threshold residue is distinct from the overlap at a photon
separator $\alpha^2\ll\epsilon_s\ll1$.
The common expansion of the low- and high-energy regions gives opposite
boundary terms proportional to $\epsilon_s^{-3/2}$ and
$\epsilon_s^{-1/2}$. Including the external-state response of the
leading contact tail leaves one copy of $I$; neither homogeneous
endpoint supplies a finite separator-independent constant.
Pure contact terms cancel under $\Delta$, including the
logarithmic coefficient at this order:
$\Delta\mathcal A_{71}=0$, $A_{71}^{H}=A_{50}^{\rm SE}/2$
\cite{Karshenboim1997}.

\paragraph{Atomic $S$- and $P$-state checks.}
With the conventional atomic $n^{-3}$ factor extracted, the relative
predictions are
\begin{align}
 A_{70}(nS)-A_{70}(1S)&=A_{50}^{\rm SE}
 \left[\frac32+\frac1n-\frac{5}{2n^2}
       -\gamma_{\rm E}-\psi(n)+\ln n\right]
       +c_E\frac{n^2-1}{2n^2},\nonumber\\
 \overline A_{70}(nP)&=c_P\frac{n^2-1}{3n^2},\qquad
 \overline X(nP)=\frac{X(nP_{1/2})+2X(nP_{3/2})}{3}.
 \label{sm:a70-atomic-tests}
\end{align}
The $S$-state Coulomb iteration uses the convention of
Ref.~\cite{JentschuraCzarneckiPachucki2005}.
For $P$ states the contact and its iteration vanish, while
$Y_P=(n^2-1)/(3n^5)$; the centroid retains scalar products of spin
operators. Table~\ref{sm:a70-tests} compares these predictions with
extrapolations of published all-order $Z=1$--5 data:
the $1S$, $2S$, and $2P$ values are from
Ref.~\cite{JMS2001PValidation}, and the $3S$ and $4S$ values
are from Ref.~\cite{JM2004SValidation}.
The $A_{60}$ inputs are taken from
Refs.~\cite{CzarneckiJentschuraPachucki2005PRL,JentschuraEtAl2003A60}
for $S$ and $P$ states, respectively.
With $q=Z\alpha$, $L=\ln q^{-2}$ and the published
$\alpha^{-1}=137.036$, the fitted functions are
\begin{equation}
 H_S(q)=\frac{G_{\rm SE}(nS;q)-G_{\rm SE}(1S;q)
                 -[A_{60}(nS)-A_{60}(1S)]}{q},\qquad
 H_P(q)=\frac{\overline G_{\rm SE}(nP;q)-\overline A_{60}(nP)}{q}.
 \label{sm:a70-reduced-fits}
\end{equation}
Their intercepts give the coefficients in Eq.~\eqref{sm:a70-atomic-tests}.

\paragraph{Double logarithm used in the extrapolation.}
The coefficient of $qL^2$ in the reduced functions is obtained from
the local logarithmic residue. Let $w_2$ denote the order-$q^2$
correction of the squared upper $S_{1/2}$ cusp amplitude after the
radial Dirac power is factored out. Expanding the normalized upper
component as
$\phi_R+q^2(G'h_B\phi_R-p^2\phi_R/8)$ gives
$\Delta w_2=\Delta(M_1-M_2)/16-X_E/2$.
The leading contact logarithm fixes its contribution to
$\Delta\mathcal A_{82}$ as $-\Delta w_2$.

The central Coulomb calculation performed here, with the atomic
$n^{-3}$ factor removed, gives
$A_{82}(2S)-A_{82}(1S)=157/240-\ln2$ and
$A_{82}(2P_{1/2},2P_{3/2})=(-29/80,-19/48)$.
For $2S-1S$, the cusp-amplitude difference is $3/16+\ln2$ and
$X_E=3/8$, fixing the remaining energy coefficient to $101/45$.
The regular $P_{1/2}$ and $P_{3/2}$ angular weights are $Y_P/9$
and $2Y_P/9$; the $2P$ normalization gives their combined
coefficient as
$(12/9)(-29/80-2\times19/48)=-277/180$.
Thus
\begin{equation}
 \Delta\mathcal A_{82}
 =-\Delta w_2+\frac{101}{45}X_E-\frac{277}{180}Y_P
 =-\frac{I}{A_{50}^{\rm SE}}
       +\frac{247}{90}X_E-\frac{277}{180}Y_P .
 \label{sm:a82-derivation}
\end{equation}
For the four rows below, the fixed coefficients of $qL^2$ are
$-0.0389805$, $0.0655852$, $0.1397473$, and $-277/720$,
respectively. This local-logarithm construction supplies the atomic
extrapolation constraints and the molecular diagnostic; it is not
a separate full higher-order molecular matching calculation.

\begin{table}[htbp]
\centering\small
\caption{Checks against low-charge atomic tables. The ranges propagate
the tabulated errors, assumed independent across charges; they are
not estimates of binding-expansion truncation. The first three fits
use the displayed basis functions. In the last column the analytic
$qL^2$ term is subtracted before fitting $1,qL,q$.}
\label{sm:a70-tests}
\setlength{\tabcolsep}{3.5pt}
\begin{tabular}{@{}lrrrrr@{}}
\toprule
Coefficient & Prediction & $1,qL,q$ & $1,qL,q,q^2$ & $1,qL^2,qL,q$ & $A_{82}$ fixed\\
\midrule
$2S-1S$ & $2.970089$ & $2.9326(129)$ & $2.9720(523)$ & $2.9947(859)$ & $2.940(13)$\\
$3S-1S$ & $2.481503$ & $2.5541(649)$ & $3.2418(3454)$ & $3.8623(6011)$ & $2.541(65)$\\
$4S-1S$ & $1.961486$ & $1.7692(2661)$ & $1.6793(14741)$ & $1.7424(25462)$ & $1.74(27)$\\
$\overline A_{70}(2P)$ & $2.945753$ & $2.8804(103)$ & $2.8830(572)$ & $2.8779(978)$ & $2.960(10)$\\
\bottomrule
\end{tabular}
\end{table}

With $A_{82}$ fixed, the $2P$ fit gives $2.960(10)$ with
$\chi^2/{\rm dof}=1.54/2$, consistent with the analytic $2.945753$.
Conversely, fixing that intercept and fitting the logarithm gives
$\overline A_{82}(2P)=-0.311(49)$, with $\chi^2/{\rm dof}=1.30/2$,
consistent with $-277/720=-0.384722\ldots$.
For $2S-1S$, adding $q^2$ to the fixed-$A_{82}$ fit gives $2.975(52)$,
compared with the analytic $2.970089$.
The $3S$ and $4S$ extrapolations are less stable; the fixed-$A_{82}$
$3S-1S$ fit has $\chi^2/{\rm dof}=8.19/2$.
These are conditional compatibility tests: changing the higher-order
fit terms can shift the intercept by more than its formal numerical
error. The molecular results use the analytically matched coefficients
in Eq.~\eqref{sm:a70-coefficients}.

\paragraph{New hydrogenic reference result.}
For an infinitely heavy point nucleus, our atomic calculation gives
\begin{equation}
 A_{70}^{\rm H}(1S)=44.35(2).
 \label{sm:atomic-result}
\end{equation}
This new determination agrees with the earlier extrapolation estimate
$44.4$ in Ref.~\cite{KorobovHilicoKarr2017}.
We evaluate the all-order Dirac--Coulomb self-energy at eight charges,
$0.25\leq Z\leq3$, using a Coulomb-gauge potential expansion with
accelerated partial-wave convergence \cite{YerokhinHarmanKeitel2025}.
After subtracting the known lower-order terms, we form
\begin{equation}
 \mathcal R(q)=\frac{G_{\rm SE}(1S;q)-A_{60}^{\rm H}}{q}
                  -A_{71}^{\rm H}\ln q^{-2},\qquad
 q=Z\alpha_{\rm grid},\quad \alpha_{\rm grid}^{-1}=137.036.
 \label{sm:atomic-extraction}
\end{equation}
The common input is $A_{60}^{\rm H}=-30.92414946(1)$
\cite{CzarneckiJentschuraPachucki2005PRL}.
The limit of $\mathcal R(q)$ as $q\to0$ is $A_{70}^{\rm H}$;
analytic relations among the
higher-order logarithms constrain the extrapolation. The parenthetic
value is an estimated numerical uncertainty based on the propagated
input ranges, the common $A_{60}^{\rm H}$ input, and the tested
partial-wave tails. Here the result resolves the fixed-order decomposition of
the retained physical-coupling remainder in Eq.~\eqref{sm:C8}.

\FloatBarrier
\section{Two-loop coefficient and finite-part prescription}
\label{sm:two-loop}
\paragraph{Low-energy functional.}
We use the dipole two-photon kernel of Eq.~(4.15) of
Ref.~\cite{JentschuraCzarneckiPachucki2005} and write
$f(k,s)=ks\,f_{\rm dip}(k,s)$, where $f_{\rm dip}$ is the function $P$
of that equation expressed in atomic units.
Our conventions use positive photon resolvents $R_k$ and the
static $G'$ of Sec.~\ref{sm:conventions}.
The kernel includes the central, reduced-resolvent, normalization,
and seagull terms. Both energies are measured in Hartrees.
Remove the constant edges before the molecular subtraction:
\begin{equation}
 a(k)=\lim_{s\to\infty}f(k,s),\qquad
 a_\infty=\lim_{k\to\infty}a(k),\qquad
 \mathcal H(k,s)=f(k,s)-a(k)-a(s)+a_\infty.
 \label{sm:constant-edges}
\end{equation}
With $C_\delta=\mathcal D/4$, introduce
\begin{align}
 J(k)&=-\sum_i\langle p_i\phi_R|R_k|p_i\phi_R\rangle,\qquad
 n(k)=k\left.\partial_tJ(k;H_R+tC_\delta)\right|_{t=0},\nonumber\\
 C(k)&=\Delta n(k)-\frac R2\frac{\dd\langle\mathcal D\rangle_R}{\dd R},
 \qquad D_N=\frac{\Delta M_1}{4}+\frac{\Delta M_6}{8}.
 \label{sm:response}
\end{align}
The derivative acts on both states, the Hamiltonian, and its eigenvalue:
$\delta\phi=G'C_\delta\phi$,
$\delta E=\langle C_\delta\rangle$, and
$\delta R_k=-R_k(C_\delta-\delta E)R_k$.
Use $\eta(k)=(1+k)^{-1}$, whose Hartree finite part is
$\operatorname{FP}\int_0^\infty\eta(k)\dd k=0$. Then
\begin{align}
 \Delta N&=\frac23\int_0^\infty[C(k)-D_N\eta(k)]\dd k,\nonumber\\
 \Delta b_L&=\frac49\int_0^\infty\!\dd k\int_0^\infty\!\dd s\,
 [\Delta\mathcal H(k,s)-C(k)\eta(s)-C(s)\eta(k)
                                      +D_N\eta(k)\eta(s)].
 \label{sm:bL}
\end{align}
The relative subtraction precedes the finite part (in $s$, then $k$).
The last term restores the overlap of the two logarithmic edges.
For a sign check, with $v_i=p_i\phi_R$ the seagull is
\begin{equation}
 f_{\rm sg}=ks\sum_i\langle v_i|
     R_kR_s+(R_k+R_s)/(k+s)|v_i\rangle.
 \label{sm:seagull}
\end{equation}
In particular, $f_{\rm sg}(k,k)=2j(k)-kj'(k)$ for
$j(k)=k\sum_i\langle v_i|R_k|v_i\rangle$.
This specifies the resolvent-product sign when comparing the conventions
of Refs.~\cite{PachuckiJentschura2003,JentschuraCzarneckiPachucki2005}.
Changing the subtraction scale requires the corresponding change of
local coefficients; the tabulated combination is $\Delta b_L+C_{\rm rm}$.

\paragraph{Matched operators.}
In the matched external-field NRQED basis of
Ref.~\cite{JentschuraCzarneckiPachucki2005} and the atomic convention of
the companion calculation~\cite{Bpriv},
\begin{equation}
 C_{\rm rm}=c_N\Delta N+\sum_{j=1}^6c_j\Delta M_j
              +\frac14(C_aI_s+C_b\Delta M_5),\qquad
 I_s=\Delta\langle r_A^{-4}+r_B^{-4}\rangle.
 \label{sm:rm}
\end{equation}
Every electronic resolvent contains $V_A+V_B$. Pure source-local contact
terms cancel against $wX_{\rm H}$, whereas propagation between the centers,
the regular local gradient, and the cross field remain in the matrix
elements. The spin-scalar projection removes the single-spin generalized
Bethe logarithms $\beta_4,\beta_5$, but retains $M_3$.
The following constants are the nonlogarithmic terms in the same Hartree
prescription. Put $l=\ln2$, $x=-l$, $z_2=\zeta(2)$, $z_3=\zeta(3)$:
\begin{align}
 c_N&=\frac{38}{45}-\frac43l,\nonumber\\
 c_1&=-\frac{42923}{259200}+\frac9{16}z_2l-\frac5{36}z_2
           -\frac9{64}z_3+\frac{19}{135}x+\frac{x^2}{9},\nonumber\\
 c_2&=\frac{2179}{10368}-\frac9{16}z_2l+\frac5{36}z_2+\frac9{64}z_3,
 \qquad
 c_3=\frac{233}{576}-\frac34z_2l+\frac18z_2+\frac3{16}z_3,\nonumber\\
 c_4&=-\frac{197}{2304}+\frac3{16}z_2l-\frac1{32}z_2-\frac3{64}z_3,\nonumber\\
 c_5&=-\frac{83}{1152}+\frac{17}{8}z_2l-\frac{59}{72}z_2
           -\frac{17}{32}z_3+\chi_{\rm vp},\nonumber\\
 c_6&=-\frac{87697}{345600}+\frac9{10}z_2l-\frac{2167}{9600}z_2
           -\frac9{40}z_3+\frac{19}{270}x+\frac{x^2}{18},\nonumber\\
 \chi_{\rm vp}&=-\frac{391}{648}+\frac{205}{576}z_2,\qquad
 C_a=-\frac{59\pi^2}{1152},\qquad C_b=\frac{43}{36}-\frac{133\pi^2}{864}.
 \label{sm:two-loop-coefficients}
\end{align}
For example, $c_N=-0.07975179630215$ and $c_5=0.3463536160694$.
The SESE coefficients follow from Eq.~(4.18) of
Ref.~\cite{JentschuraCzarneckiPachucki2005}; add the radiative-photon,
Coulomb-photon, and pure-VP contributions of its Eqs.~(5.1), (6.1), and
(7.6). In particular, Coulomb-photon VP changes $c_N$ by $-4/15$.
The additional $\chi_{\rm vp}(\nabla V)^2$ contribution in Eq.~(B12b)
of that reference is included once in $c_5$; it is absent from the
collected Eq.~(8.1). Its atomic consistency check is given in
Ref.~\cite{Bpriv}. The coefficients $C_a,C_b$ are the field-square
operators of Ref.~\cite{Szafron2019}.
These references specify the matched input; the molecular calculation
evaluates it with the common relative prescription above.

\paragraph{Two distinct fields and the other nucleus.}
The electron operator contains the total electric field:
\begin{equation}
 \Delta M_5=I_s+2I_c,\qquad
 I_c=\left\langle\frac{\mathbf r_A\cdot\mathbf r_B}{r_A^3r_B^3}\right\rangle_R.
 \label{sm:fields}
\end{equation}
Thus replacing $\Delta M_5$ by $I_s$ would discard a molecular term.
At a nucleus, expanding the square of the electron field plus the field
of the other nucleus gives an additional mixed and internuclear term.
With $A$ at the origin and $B$ at $R\mathbf e_z$, the
Hellmann--Feynman relation
$E_R'=\langle z/r_A^3\rangle=\langle(R-z)/r_B^3\rangle$ yields
\begin{equation}
 F_{\rm o}=-\frac{C_a}{R^2}E_R'+\frac{C_a}{2R^4}
 =\frac{C_a}{4}\left[-\frac4{R^2}\frac{\dd E_R}{\dd R}+\frac2{R^4}\right].
 \label{sm:Fo}
\end{equation}
The electronic part at a nucleus is already in $C_aI_s/4$;
Eq.~\eqref{sm:Fo} supplies only the added nuclear attachments.
Both terms vanish at dissociation. At $R=2a_0$,
$C_{\rm rm}=0.531597714$ and $F_{\rm o}=0.015832471$.

\section{Numerical evaluation and checks}
\label{sm:numerics}

The electronic orbitals and response functions are evaluated in prolate
spheroidal coordinates, $\xi=(r_A+r_B)/R$, $\eta=(r_A-r_B)/R$.
In the scalar gerade sector the basis consists of
$e^{-\beta(\xi-1)}L_n[2\beta(\xi-1)]P_l(\eta)$ with even $l$;
associated Laguerre and Legendre functions are used in the other
azimuthal sectors. The radial interval is infinite. Coulomb cusp
terms and singular sources are removed analytically before the
finite response contractions are assembled. For the one-loop
scalar responses, the principal basis comparison is
$(N_\xi,N_\eta)=(104,60)$ versus $(140,80)$; additional tests vary
$\beta$, source quadratures, and the reference state. At $R=2a_0$,
increasing the settings to $(164,96)$ changes
$\Delta\mathcal A_{70}$ by $1.05\times10^{-9}$.
The two-loop photon integrals use their relative, subtracted kernels;
the retained high-energy tail of $\Delta N$ is varied separately.

All central functions are tabulated at the same 67 separations,
$0.25\le R/a_0\le32$. Cubic not-a-knot splines are used for
$\Delta b_L,C_{\rm rm},w,F_{\rm o}$, while the one-loop
components use a cubic interpolation joined to their analytic
$R^{-4}$ dissociation behavior. The two additional BL nodes
$R/a_0=1.3125$ and $5.75$ test the interpolation; including them
changes the principal $f_2,f_5$ projections by only
$1.64\times10^{-5}$ and $4.36\times10^{-5}$ Hz. The electronic
curve is qualified here through the reported rovibrational
projections. The $R=0.25a_0$ BL value is a diagnostic node without
an assigned pointwise uncertainty; its full-amplitude variation
changes every listed transition by less than $8.1\times10^{-14}$ Hz.

A separate solution of the two one-loop response equations, using
logarithmic and dipole augmentation and Duffy quadrature, gives
$\Delta\mathcal A_{70}(2a_0)=-3.23597757439$, compared with
$-3.23597753897$ in the central calculation; both use the same
hard coefficients.
A separate spectral-element solution of the stated radial Hamiltonian
reproduces all 288 level updates within $5.0\times10^{-8}$ Hz.

The numerical allowances in the uncertainty table combine basis,
quadrature, interpolation, photon-tail, radial-step, and domain
variations for each transition. They are empirical allowances in
the specified radial model. The level set obeys
$\max P(R>12a_0)=2.462\times10^{-9}$, and the largest
outer-wall variation is $1.15\times10^{-7}$ Hz. Application to
levels closer to dissociation requires a new interpolation and
domain assessment.

AI assistance in the theoretical and computational work is described
in the Letter's AI Use Disclosure.

\section{From electronic functions to level and transition updates}
\label{sm:lines}
For each isotopologue use $\mu=m_Am_B/(m_A+m_B)$, with
$m_p/m_e=1836.152673426$ and $m_d/m_e=3670.482967655$.
The reduced radial function is normalized in $\dd R$ and solves
\begin{equation}
 H_N^{\rm rad}=-\frac1{2\mu}\frac{\dd^2}{\dd R^2}
 +\frac{N(N+1)}{2\mu R^2}+E_R+\frac1R
 +\frac{H^*(R)+H^+(R)}{2\mu}.
 \label{sm:radial}
\end{equation}
The clamped-nuclei energy curve and diagonal adiabatic potentials
are the ancillary data described in Sec.~IV.A of
Ref.~\cite{Korobov2018}.
The last term in Eq.~\eqref{sm:radial} is the diagonal adiabatic
correction; the radial averaging uses this single electronic surface.
Dirichlet walls at $0.4a_0$ and $20a_0$, radial steps $0.001a_0$ and
$0.0005a_0$, and the extrapolation $[4X(h_R/2)-X(h_R)]/3$ define the
projections. Cubic electronic interpolation and a piecewise-linear radial
wavefunction are integrated by three-point Gauss quadrature on their
common knots. The long-distance one-loop interpolation uses the known
scaled asymptotic form. Domain and independent radial checks are described
in Sec.~\ref{sm:numerics}.

For a level $s=(v,N)$, define the following quantities in Hz:
\begin{align}
 C_s&=K_B\int |u_s|^2w\,\dd R,&
 D_s&=K_A\int |u_s|^2\Delta\mathcal A_{70}\,\dd R,\nonumber\\
 \widetilde G_s&=K_B\int |u_s|^2(\Delta b_L+C_{\rm rm}+F_{\rm o})\,\dd R,&
 J_s&=D_s+\widetilde G_s,\qquad T_s=\delta G_{\rm eff}C_s+J_s.
 \label{sm:levels}
\end{align}
For transition $i=(l,u)$, use upper minus lower throughout:
\begin{equation}
 c_i=C_u-C_l,\quad d_i=D_u-D_l,\quad
 \widetilde g_i=\widetilde G_u-\widetilde G_l,\quad
 j_i=d_i+\widetilde g_i,\qquad
 \boxed{\Delta\nu_i=T_u-T_l=c_i\delta G_{\rm eff}+j_i.}
 \label{sm:update}
\end{equation}
Equivalently the signed kernel is $K_i=|u_u|^2-|u_l|^2$, with
$\int K_i\dd R=0$. The one- and two-loop terms use the same states.

\paragraph{Atomic reference and retained contributions.}
Start from a prediction based on the radiative organization of
Ref.~\cite{KorobovKarr2021}, using the same fundamental constants,
contact densities, and atomic one-loop input as the new terms.
The constants and radial model are specified in Sec.~\ref{sm:conventions}
and Eq.~\eqref{sm:radial}; historical frequencies evaluated with other
constants must first be brought to these common inputs. Retain the physical-coupling
self-energy remainder
\begin{equation}
 C_{8+}^{\rm H}=A_{71}^{\rm H}L_\alpha+A_{70}^{\rm H}+R_{{\rm H},>8}
 =86.8684162392,\qquad L_\alpha=\ln\alpha^{-2},
 \label{sm:C8}
\end{equation}
as reconstructed from
$C_{8+}^{\rm H}=[G_{\rm SE}^{\rm H}(\alpha)-A_{60}^{\rm H}]/\alpha$,
using $G_{\rm SE}^{\rm H}(\alpha)=-30.290240(20)$ from
Ref.~\cite{CODATA2022}, Table VII, and
$A_{60}^{\rm H}=-30.92414946(1)$ from
Ref.~\cite{CzarneckiJentschuraPachucki2005PRL}, Table I.
The displayed digits of $C_{8+}^{\rm H}$ specify the working central value.
Our result $A_{70}^{\rm H}=44.35(2)$ in Eq.~\eqref{sm:atomic-result}
determines its fixed-order decomposition.
At fixed $C_{8+}^{\rm H}$, a change of $A_{70}^{\rm H}$ is canceled by the
opposite change of $R_{{\rm H},>8}$; it produces no frequency shift and
is not an additional independent uncertainty in Eq.~\eqref{sm:update}.
The separate fixed-order input is $B_{60}^{\rm H}=-116.77(10)$
\cite{Bpriv}. The atomic remainder change at physical $\alpha$ is a
distinct input, including its logarithmic-convention transfer:
\begin{align}
 \delta G_{\rm eff}
 &=-106.54-15.027-2.713+0.195452+94.5
       -\left[\frac{493}{648}-\frac{61}{144}\zeta(2)\right]L_\alpha
       =-30.2142419779.
 \label{sm:deltaG}
\end{align}
Here $-94.5$ is the old remainder, $-15.027$ the free-loop sum,
and the other nonlogarithmic inputs come from Ref.~\cite{Bpriv}; the
free-loop convention is that of Ref.~\cite{YerokhinIndelicatoShabaev2008}.
The SEVP transfer into the remainder cancels the opposite logarithmic
energy transfer. The self-energy contribution $-106.54(85)$ at physical
$\alpha$ can be compared with the all-order extrapolation
$G_{60}(Z=1)=-104.1(3.8)$ of Ref.~\cite{YHK2024}, Eq.~(7).
Both include higher binding orders; Eq.~\eqref{sm:deltaG} is not obtained
by replacing the physical remainder with $B_{60}$.

The known one-loop logarithm, one-loop VP, nuclear Breit--Pauli--SE/VP
iterations, and the two-loop nuclear iterations of
Ref.~\cite{KorobovKarr2021} are each retained once. The other lower-order,
relativistic, recoil, and finite-size terms of the reference theory are
also retained once.
The local three-loop term $c_iC_{50}/\pi$, with $C_{50}=-2.785(83)$
\cite{Cpriv}, is absent from Ref.~\cite{KorobovKarr2021} and is tabulated
separately. It adds $+5.7472$ Hz to $f_2$ and $+11.7425$ Hz to $f_5$;
it must not be added again to a later reference that already includes it.
Its uncertainty, $|c_i|\,0.083/\pi$, is also separate from the budget below.
A changed atomic one-loop input would instead add
$\pi c_i\delta C_{8+}^{\rm H}$. The updates in Table~\ref{sm:transitions}
can therefore be added to a reference with these common inputs.
They are not total transition frequencies or theory--experiment residuals.

The revised $m\alpha^6$ contribution from three-body calculations
\cite{KorobovKarrZhong2025,ZhongEtAl2026} is another separate update.
For HD$^+$ $(v,N)=(0,0)\to(1,1)$, Table IV of
Ref.~\cite{ZhongEtAl2026} gives $-1772.313(35)$ kHz, compared with
the earlier $-1770.95(10)$ kHz: the change is $-1.363$ kHz.
The quoted 35 Hz uncertainty belongs to the revised contribution.
Neither this shift nor $C_{50}$ is included in $\Delta\nu_i$.
The radiative budget in Sec.~\ref{sm:uncertainty} replaces only the
corresponding remainder uncertainties. Other theory and constant
uncertainties must be retained. For example, the adiabatic $m\alpha^7$
term for the pure vibrational HD$^+$ $(0,0)\to(1,0)$ interval has an
estimated 0.1 kHz uncertainty in Ref.~\cite{KorobovKarr2021}, Table II;
this is a different interval from the measured $(0,0)\to(1,1)$ line.
For dissociation or ionization one also needs the matching threshold update.

\begin{table}[!ht]
\centering\small
\caption{Radiative changes for eight intervals. Quantum numbers are $(v,N)$; every numerical column is in Hz. The update $\Delta\nu_i=c_i\delta G_{\rm eff}+j_i$ is relative to the specified reference prescription and is not the complete transition frequency.}
\label{sm:transitions}
\setlength{\tabcolsep}{3.4pt}
\begin{tabular}{lllrrrrr}\toprule
Ion&Line&Interval&$c_i$&$d_i$&$\widetilde g_i$&$j_i$&$\Delta\nu_i$\\\midrule
HD$^+$ & $f_{\rm rot}$ & $(0,0)\!\to\!(0,1)$ & -0.117018 & +1.736 & -2.310 & -0.574 & +2.962 \\
HD$^+$ & $f_1$ & $(0,0)\!\to\!(1,1)$ & -3.116165 & +71.970 & -68.155 & +3.815 & +97.968 \\
H$_2^+$ & $f_{\rm H}$ & $(0,2)\!\to\!(1,2)$ & -3.403643 & +80.536 & -75.368 & +5.168 & +108.006 \\
D$_2^+$ & $f_{\rm D}$ & $(0,0)\!\to\!(1,0)$ & -2.485769 & +57.710 & -54.139 & +3.571 & +78.676 \\
H$_2^+$ & $f_2$ & $(1,0)\!\to\!(3,2)$ & -6.483091 & +160.862 & -153.014 & +7.848 & +203.730 \\
HD$^+$ & $f_5$ & $(0,0)\!\to\!(5,1)$ & -13.245995 & +336.245 & -315.776 & +20.469 & +420.687 \\
HD$^+$ & $f_9$ & $(0,3)\!\to\!(9,3)$ & -20.431694 & +575.320 & -537.784 & +37.536 & +654.864 \\
HD$^+$ & $f_{\rm hot}$ & $(7,1)\!\to\!(15,0)$ & -10.662363 & +422.825 & -399.681 & +23.145 & +345.300 \\
\bottomrule\end{tabular}
\end{table}

\paragraph{Using the level tables.}
The file \path{h2p_A70B60_radiative_levels_288.csv} identifies each level by
\texttt{ion}, \texttt{v}, and \texttt{N}. Select the lower and upper
states of the same isotopologue. Subtract the lower-state
\texttt{T\_update\_Hz} value from the upper-state value. For example,
the printed H$_2^+$ values for $(1,0)\to(3,2)$ give
\begin{equation}
 \Delta\nu_{f_2}=(-3699.711)-(-3903.441)
                 =+203.730\;\mathrm{Hz}.
\end{equation}
The corresponding CSV result is $+203.7296925382$ Hz; the difference
is due to printed rounding. In general, rounding the two printed
level contributions can change their difference by at most $0.001$ Hz.
The extra CSV digits support subtraction and do not specify the
physical accuracy.

Subtracting \texttt{C\_Hz}, \texttt{D\_A70\_Hz},
\texttt{Gtilde\_Hz}, and \texttt{J\_Hz} in the same order gives
$c_i,d_i,\widetilde g_i,j_i$. These differences also appear in
\path{h2p_A70B60_transition_updates_8.csv} for the eight selected intervals;
its \texttt{block\_change\_Hz} column is $\Delta\nu_i$.
Add this update to the reference prediction described above.
The upper-minus-lower difference of the separately tabulated
\texttt{C50\_separate\_Hz} values is included only when absent
from that prediction. The uncertainty
budget for each selected interval is given in
\path{h2p_A70B60_radiative_uncertainties_8.csv}; it is not obtained by
combining independent errors assigned to the two levels.

The updates apply to spin-averaged rovibrational frequencies. Comparison
with resolved hyperfine components also requires their spin-dependent
shifts. For the extraction of spin-averaged HD$^+$ frequencies and their
correlations, see Ref.~\cite{KarrKoelemeij2023}.

\FloatBarrier
\section{Radiative uncertainty and use of the tables}
\label{sm:uncertainty}
For the remaining radiative terms we adopt
\begin{equation}
 u_{{\rm rad},i}^2=u_{{\rm SE},i}^2+u_{2,\rm mol,i}^2+u_{2,\rm H,i}^2
                     +u_{{\rm num},i}^2,\qquad
 u_{{\rm SE},i}=0.072|d_i|,\quad
 u_{2,\rm mol,i}=0.25|\widetilde g_i|,\quad u_{2,\rm H,i}=1.2|c_i|.
 \label{sm:uncertainty-eq}
\end{equation}
The one-loop fraction is motivated by $|R_{{\rm H},>8}/A_{70}^{\rm H}|
\simeq0.072$, assuming a similar fractional molecular departure from
contact scaling. The two-loop allowance is about $3.5\alpha L_\alpha$;
the atomic scale rounds $\sqrt{0.85^2+0.4^2+0.7^2}$ upward to $1.2$.
For HD$^+$ $(0,0)\to(0,1)$, replace the first scale by $0.26$ Hz,
covering the tested next-order electronic double logarithm and its nuclear
iteration. Known higher-order subsets support the adopted scales: their
paired one-loop contributions are $8.1$ and $16.1$ Hz for $f_2,f_5$,
and the evaluated two-loop subsets give $9.0$ and $17.1$ Hz. They inform
the allowances and are not added to the central shifts. No additional
cancellation between omitted loop orders is assumed. The quadrature is an
empirical estimate of radiative uncertainty, not a bound or the full
uncertainty of a transition frequency.

\paragraph{Higher-order checks.}
In the fixed-nuclei local-region expansion, the highest next-order
logarithms are contact-scaled, $\Delta\mathcal A_{83}=\Delta B_{72}=0$.
The one-loop double-logarithmic coefficient follows from the local
response reduction in Sec.~\ref{sm:one-loop},
Eq.~\eqref{sm:a82-derivation}. Its contribution to the diagnostic used above is
\begin{equation}
 \Delta\mathcal A_{82}=-\frac{I}{A_{50}^{\rm SE}}
                   +\frac{247}{90}X_E-\frac{277}{180}Y_P,\qquad
 a_i=K_A\alpha L_\alpha^2\int K_i\Delta\mathcal A_{82}\,\dd R
       -\frac{\alpha L_\alpha^2}{A_{50}^{\rm SE}}
               \delta\nu_i^{({\rm BP}\times A_{50}),\rm vib}.
 \label{sm:higher-check}
\end{equation}
The last term uses the nuclear Breit--Pauli--$A_{50}$ iteration already
present in the reference calculation. This local-region expression and
the evaluated two-loop subsets test the size of the allowances; a full
higher-order molecular calculation is not used to shift the centers.

\begin{table}[!ht]
\centering\small
\caption{Estimated remaining radiative uncertainty scales, in Hz. $u_{\rm rad}$ is the quadrature sum of the four component columns; the last column rounds it upward to 1 Hz (0.1 Hz for pure rotation). These are not total theoretical uncertainties.}
\label{sm:uncertainties}
\setlength{\tabcolsep}{5pt}
\begin{tabular}{lrrrrrr}\toprule
Line&$u_{\rm SE}$&$u_{2,\rm mol}$&$u_{2,H}$&$u_{\rm num}$&$u_{\rm rad}$&Adopted\\\midrule
HD$^+$ $f_{\rm rot}$ & 0.26 & 0.58 & 0.14 & 0.01 & 0.65 & 0.7 \\
HD$^+$ $f_1$ & 5.18 & 17.04 & 3.74 & 0.30 & 18.20 & 19 \\
H$_2^+$ $f_{\rm H}$ & 5.80 & 18.84 & 4.08 & 0.30 & 20.13 & 21 \\
D$_2^+$ $f_{\rm D}$ & 4.16 & 13.53 & 2.98 & 0.30 & 14.47 & 15 \\
H$_2^+$ $f_2$ & 11.58 & 38.25 & 7.78 & 0.30 & 40.72 & 41 \\
HD$^+$ $f_5$ & 24.21 & 78.94 & 15.90 & 0.30 & 84.09 & 85 \\
HD$^+$ $f_9$ & 41.42 & 134.45 & 24.52 & 0.43 & 142.80 & 143 \\
HD$^+$ $f_{\rm hot}$ & 30.44 & 99.92 & 12.79 & 0.55 & 105.24 & 106 \\
\bottomrule\end{tabular}
\end{table}

\FloatBarrier

The common atomic remainder is a single shared input. If $u_G=1.2$ is
treated as its standard uncertainty, its covariance is
$\operatorname{Cov}_{G}(i,j)=u_G^2c_ic_j$.
The molecular scales in Eq.~\eqref{sm:uncertainty-eq} do not specify a
full covariance. In particular, uncertainties for a new transition cannot
be found by treating the errors of its two levels as independent; the
signed transition projections must be evaluated first.

\paragraph{Tabulated data.}
Table~\ref{sm:electronic-table} gives all 67 electronic nodes.
Tables~\ref{sm:levels-low} and \ref{sm:levels-high} give $C_s,T_s$ for all
288 levels with $v=0,\ldots,15$ and $N=0,\ldots,5$.
Any bound--bound line within this set follows directly from
Eq.~\eqref{sm:update}.
The printed precision is for numerical reconstruction; the full components
and digits are in the ancillary CSV files. The level set does not include
states arbitrarily close to dissociation or impose nuclear-spin selection
rules. The tabulated quantities have the scope of the radial model in
Eq.~\eqref{sm:radial}; additional levels require a renewed domain check.
The ancillary files provide electronic functions, component level shifts,
eight line updates, their uncertainty budgets, atomic inputs, and the
eight-line common atomic covariance. A column dictionary and the mapping between printed line labels and
CSV identifiers accompany the files. Join the line and uncertainty tables
by their \texttt{line} identifiers, and use both row and column identifiers
for the covariance matrix: its ordering differs from the transition table.
No software is required to use the tables.

\FloatBarrier
\begingroup\small
\setlength{\itemsep}{1pt}

\endgroup
\clearpage
\section{Electronic functions and level tables}
\refstepcounter{table}\label{sm:electronic-table}\noindent\textbf{Table \thetable.} Electronic functions at all 67 nodes.\par\medskip
\noindent The distance $R$ is given in Bohr radii; all function values are dimensionless. The electronic $B_{60}$ difference is $\Delta B_{60}=\Delta b_L+C_{\rm rm}$; $F_{\rm o}$ is added separately in the level projections. More digits are retained in the CSV file for numerical reuse, without implying a uniform pointwise accuracy.
\par\medskip
\begin{center}
\begingroup\fontsize{8}{8.5}\selectfont\setlength{\tabcolsep}{8pt}\renewcommand{\arraystretch}{0.94}
\begin{tabular}{rrrrrr}\toprule
$R/a_0$&$w$&$\Delta\mathcal A_{70}$&$\Delta b_L$&$C_{\rm rm}$&$F_{\rm o}$\\\midrule
0.25 & 8.987041 & -84.71456 & -488.2915 & -26.3955 & -59.66662 \\
0.3 & 8.061017 & -48.95024 & -246.056 & -15.40177 & -27.55769 \\
0.35 & 7.264479 & -30.78943 & -115.2713 & -8.862405 & -14.11392 \\
0.4 & 6.577874 & -21.17567 & -42.2572 & -4.846416 & -7.776793 \\
0.45 & 5.984089 & -15.91356 & -0.9045038 & -2.329777 & -4.5197 \\
0.5 & 5.468574 & -12.94178 & 22.41209 & -0.7355233 & -2.732318 \\
0.525 & 5.236274 & -11.96134 & 29.79277 & -0.1720663 & -2.148794 \\
0.55 & 5.019137 & -11.20324 & 35.17684 & 0.2763023 & -1.70021 \\
0.575 & 4.815955 & -10.60979 & 39.01729 & 0.6320629 & -1.352108 \\
0.6 & 4.625627 & -10.13848 & 41.66204 & 0.9130382 & -1.079698 \\
0.625 & 4.447152 & -9.757851 & 43.37982 & 1.133439 & -0.8649075 \\
0.65 & 4.279616 & -9.444559 & 44.37928 & 1.304654 & -0.6943976 \\
0.675 & 4.122187 & -9.181228 & 44.82308 & 1.435853 & -0.5582154 \\
0.7 & 3.974104 & -8.95491 & 44.83855 & 1.53445 & -0.4488573 \\
0.725 & 3.834675 & -8.755955 & 44.52564 & 1.606463 & -0.3606132 \\
0.75 & 3.703266 & -8.577168 & 43.96297 & 1.656793 & -0.2891 \\
0.775 & 3.579297 & -8.413196 & 43.21259 & 1.689444 & -0.2309262 \\
0.8 & 3.46224 & -8.260069 & 42.32337 & 1.707695 & -0.1834481 \\
0.825 & 3.351608 & -8.114853 & 41.334 & 1.714241 & -0.1445905 \\
0.85 & 3.246957 & -7.975393 & 40.27493 & 1.711298 & -0.1127141 \\
0.875 & 3.147878 & -7.840122 & 39.17022 & 1.700693 & -0.08651644 \\
0.9 & 3.053995 & -7.707913 & 38.03875 & 1.683937 & -0.06495645 \\
0.925 & 2.964964 & -7.577967 & 36.89537 & 1.662275 & -0.04719803 \\
0.95 & 2.880467 & -7.449734 & 35.75161 & 1.636739 & -0.03256631 \\
0.975 & 2.800211 & -7.322843 & 34.61641 & 1.608185 & -0.0205141 \\
1 & 2.723926 & -7.197061 & 33.49663 & 1.577319 & -0.01059585 \\
1.1 & 2.453784 & -6.703247 & 29.25724 & 1.441023 & 0.01411384 \\
1.2 & 2.23027 & -6.225019 & 25.49468 & 1.299858 & 0.02459032 \\
1.25 & 2.132815 & -5.992899 & 23.80093 & 1.231261 & 0.02693847 \\
1.375 & 1.923098 & -5.436808 & 20.07867 & 1.070953 & 0.02839947 \\
1.5 & 1.752574 & -4.9191 & 16.99975 & 0.9294243 & 0.02676199 \\
1.625 & 1.61243 & -4.441584 & 14.44898 & 0.8066748 & 0.02404179 \\
1.75 & 1.496204 & -4.003516 & 12.32366 & 0.7009458 & 0.02110971 \\
1.875 & 1.399075 & -3.602641 & 10.53903 & 0.6099906 & 0.01832869 \\
2 & 1.317391 & -3.235978 & 9.027391 & 0.5315977 & 0.01583247 \\
2.125 & 1.248345 & -2.900306 & 7.735359 & 0.4637853 & 0.01365186 \\
2.25 & 1.189751 & -2.592465 & 6.621053 & 0.4048529 & 0.01177322 \\
2.375 & 1.139888 & -2.309501 & 5.651591 & 0.3533737 & 0.01016582 \\
2.5 & 1.097384 & -2.048749 & 4.801108 & 0.3081635 & 0.008794466 \\
2.625 & 1.061132 & -1.807854 & 4.049199 & 0.2682459 & 0.007625098 \\
2.75 & 1.030233 & -1.58477 & 3.379709 & 0.2328182 & 0.006627064 \\
2.875 & 1.003948 & -1.377746 & 2.77982 & 0.2012213 & 0.005773742 \\
3 & 0.9816632 & -1.185299 & 2.239341 & 0.1729143 & 0.005042472 \\
3.125 & 0.9628652 & -1.006188 & 1.750147 & 0.147453 & 0.00441417 \\
3.25 & 0.9471199 & -0.8393879 & 1.305793 & 0.124473 & 0.003872862 \\
3.375 & 0.934057 & -0.6840612 & 0.9011447 & 0.1036748 & 0.003405205 \\
3.5 & 0.9233578 & -0.5395314 & 0.532131 & 0.08481278 & 0.003000067 \\
3.625 & 0.9147454 & -0.4052584 & 0.1955307 & 0.06768496 & 0.002648149 \\
3.75 & 0.9079772 & -0.2808141 & -0.1112014 & 0.05212543 & 0.002341673 \\
3.875 & 0.9028386 & -0.16586 & -0.3900775 & 0.0379974 & 0.002074118 \\
4 & 0.8991387 & -0.06012537 & -0.642697 & 0.02518767 & 0.001840002 \\
4.25 & 0.8953859 & 0.1245484 & -1.074093 & 0.003159908 & 0.001454312 \\
4.5 & 0.8955334 & 0.2747408 & -1.413422 & -0.01455744 & 0.001155486 \\
4.75 & 0.8985982 & 0.3920087 & -1.667192 & -0.0284272 & 0.0009224348 \\
5 & 0.9037587 & 0.4782922 & -1.841873 & -0.03884748 & 0.0007396836 \\
5.5 & 0.917744 & 0.5685903 & -1.984322 & -0.05086176 & 0.0004818872 \\
6 & 0.9333904 & 0.5723272 & -1.912034 & -0.05371959 & 0.0003197141 \\
6.5 & 0.9481998 & 0.5205235 & -1.705084 & -0.05056244 & 0.000216472 \\
7 & 0.9609243 & 0.4415164 & -1.436314 & -0.04417053 & 0.0001499351 \\
8 & 0.9790766 & 0.2771753 & -0.9071565 & -0.02927029 & $7.74636\!\times\!10^{-5}$ \\
9 & 0.9892674 & 0.1564186 & -0.5217376 & -0.01737558 & $4.411675\!\times\!10^{-5}$ \\
10 & 0.9945389 & 0.08400336 & -0.287015 & -0.009769997 & $2.731105\!\times\!10^{-5}$ \\
12 & 0.9984582 & 0.02408424 & -0.08623566 & -0.002994197 & $1.250168\!\times\!10^{-5}$ \\
16 & 0.9997319 & 0.003599055 & -0.01327301 & -0.0004461186 & $3.876464\!\times\!10^{-6}$ \\
20 & 0.9999007 & 0.001250314 & -0.004566306 & -0.0001494657 & $1.583266\!\times\!10^{-6}$ \\
24 & 0.9999527 & 0.0005903169 & -0.00215459 & $-7.012585\!\times\!10^{-5}$ & $7.627753\!\times\!10^{-7}$ \\
32 & 0.9999851 & 0.0001852375 & -0.0006840293 & $-2.199278\!\times\!10^{-5}$ & $2.411623\!\times\!10^{-7}$ \\
\bottomrule\end{tabular}\endgroup
\end{center}

\clearpage
\refstepcounter{table}\label{sm:levels-low}\noindent\textbf{Table \thetable.} Level contributions: $v=0,\ldots,7$.\par\medskip
\noindent $C_{vN}$ is the sensitivity to the dimensionless atomic remainder, in Hz; $T_{vN}$ is the radiative level update in Hz at $\delta G_{\rm eff}=-30.21424197785914$. For any two listed levels of the same ion, $\Delta\nu=T_{\rm upper}-T_{\rm lower}$ and $c=C_{\rm upper}-C_{\rm lower}$. The CSV gives the separate one- and two-loop components. Printed rounding introduces at most 0.001 Hz in an upper-minus-lower update. These values are not complete level energies.
\par\medskip
\begin{center}\begingroup\fontsize{9}{10.3}\selectfont
\setlength{\tabcolsep}{6pt}\renewcommand{\arraystretch}{1.0}
\begin{tabular}{rrrrrrrr}\toprule
&&\multicolumn{2}{c}{H$_2^+$}&\multicolumn{2}{c}{HD$^+$}&\multicolumn{2}{c}{D$_2^+$}\\
\cmidrule(lr){3-4}\cmidrule(lr){5-6}\cmidrule(lr){7-8}
$v$&$N$&$C_{vN}$&$T_{vN}$&$C_{vN}$&$T_{vN}$&$C_{vN}$&$T_{vN}$\\\midrule
0 & 0 & 130.924936 & -4012.188 & 131.175484 & -4020.036 & 131.472413 & -4029.348 \\
0 & 1 & 130.769759 & -4008.260 & 131.058466 & -4017.074 & 131.393898 & -4027.361 \\
0 & 2 & 130.461644 & -4000.450 & 130.825696 & -4011.177 & 131.237435 & -4023.400 \\
0 & 3 & 130.004979 & -3988.853 & 130.479673 & -4002.399 & 131.004147 & -4017.487 \\
0 & 4 & 129.406138 & -3973.603 & 130.024053 & -3990.816 & 130.695695 & -4009.659 \\
0 & 5 & 128.673246 & -3954.876 & 129.463547 & -3976.530 & 130.314240 & -3999.962 \\
\addlinespace[2pt]
1 & 0 & 127.491643 & -3903.441 & 128.169840 & -3924.867 & 128.986645 & -3950.672 \\
1 & 1 & 127.346387 & -3899.760 & 128.059320 & -3922.068 & 128.911702 & -3948.774 \\
1 & 2 & 127.058001 & -3892.444 & 127.839491 & -3916.495 & 128.762365 & -3944.991 \\
1 & 3 & 126.630655 & -3881.581 & 127.512743 & -3908.199 & 128.539716 & -3939.345 \\
1 & 4 & 126.070399 & -3867.300 & 127.082571 & -3897.254 & 128.245356 & -3931.870 \\
1 & 5 & 125.384943 & -3849.768 & 126.553479 & -3883.758 & 127.881367 & -3922.611 \\
\addlinespace[2pt]
2 & 0 & 124.317883 & -3802.665 & 125.361530 & -3835.762 & 126.634635 & -3876.108 \\
2 & 1 & 124.182029 & -3799.217 & 125.257208 & -3833.117 & 126.563128 & -3874.296 \\
2 & 2 & 123.912341 & -3792.366 & 125.049723 & -3827.851 & 126.420642 & -3870.683 \\
2 & 3 & 123.512784 & -3782.196 & 124.741361 & -3820.013 & 126.208222 & -3865.292 \\
2 & 4 & 122.989106 & -3768.830 & 124.335468 & -3809.676 & 125.927411 & -3858.156 \\
2 & 5 & 122.348629 & -3752.426 & 123.836349 & -3796.931 & 125.580218 & -3849.317 \\
\addlinespace[2pt]
3 & 0 & 121.387345 & -3709.347 & 122.739583 & -3752.373 & 124.410158 & -3805.458 \\
3 & 1 & 121.260439 & -3706.121 & 122.641192 & -3749.875 & 124.341961 & -3803.728 \\
3 & 2 & 121.008552 & -3699.711 & 122.445519 & -3744.902 & 124.206076 & -3800.280 \\
3 & 3 & 120.635451 & -3690.198 & 122.154755 & -3737.502 & 124.003513 & -3795.134 \\
3 & 4 & 120.146604 & -3677.700 & 121.772099 & -3727.743 & 123.735759 & -3788.323 \\
3 & 5 & 119.548966 & -3662.367 & 121.301672 & -3715.714 & 123.404752 & -3779.888 \\
\addlinespace[2pt]
4 & 0 & 118.685743 & -3623.048 & 120.294209 & -3674.398 & 122.307539 & -3738.545 \\
4 & 1 & 118.567396 & -3620.034 & 120.201513 & -3672.041 & 122.242538 & -3736.894 \\
4 & 2 & 118.332532 & -3614.045 & 120.017183 & -3667.349 & 122.113027 & -3733.604 \\
4 & 3 & 117.984738 & -3605.160 & 119.743317 & -3660.367 & 121.919982 & -3728.694 \\
4 & 4 & 117.529214 & -3593.490 & 119.382980 & -3651.163 & 121.664837 & -3722.196 \\
4 & 5 & 116.972577 & -3579.180 & 118.940115 & -3639.820 & 121.349462 & -3714.150 \\
\addlinespace[2pt]
5 & 0 & 116.200628 & -3543.398 & 118.016698 & -3601.571 & 120.321607 & -3675.209 \\
5 & 1 & 116.090505 & -3540.587 & 117.929489 & -3599.349 & 120.259700 & -3673.635 \\
5 & 2 & 115.872003 & -3535.003 & 117.756091 & -3594.927 & 120.136359 & -3670.497 \\
5 & 3 & 115.548537 & -3526.720 & 117.498512 & -3588.349 & 119.952526 & -3665.815 \\
5 & 4 & 115.125057 & -3515.847 & 117.159688 & -3579.678 & 119.709587 & -3659.620 \\
5 & 5 & 114.607862 & -3502.520 & 116.743398 & -3568.997 & 119.409346 & -3651.950 \\
\addlinespace[2pt]
6 & 0 & 113.921220 & -3470.089 & 115.899333 & -3533.665 & 118.447668 & -3615.307 \\
6 & 1 & 113.819043 & -3467.474 & 115.817432 & -3531.574 & 118.388762 & -3613.807 \\
6 & 2 & 113.616350 & -3462.282 & 115.654608 & -3527.414 & 118.271407 & -3610.817 \\
6 & 3 & 113.316397 & -3454.582 & 115.412786 & -3521.226 & 118.096513 & -3606.357 \\
6 & 4 & 112.923900 & -3444.480 & 115.094781 & -3513.072 & 117.865417 & -3600.455 \\
6 & 5 & 112.444859 & -3432.106 & 114.704214 & -3503.031 & 117.579863 & -3593.149 \\
\addlinespace[2pt]
7 & 0 & 111.838284 & -3402.874 & 113.935318 & -3470.490 & 116.681468 & -3558.714 \\
7 & 1 & 111.743828 & -3400.452 & 113.858572 & -3468.526 & 116.625480 & -3557.287 \\
7 & 2 & 111.556501 & -3395.641 & 113.706019 & -3464.620 & 116.513948 & -3554.440 \\
7 & 3 & 111.279406 & -3388.511 & 113.479504 & -3458.812 & 116.347748 & -3550.195 \\
7 & 4 & 110.917043 & -3379.162 & 113.181728 & -3451.160 & 116.128174 & -3544.578 \\
7 & 5 & 110.475133 & -3367.719 & 112.816163 & -3441.742 & 115.856909 & -3537.627 \\
\bottomrule\end{tabular}\endgroup\end{center}

\clearpage
\refstepcounter{table}\label{sm:levels-high}\noindent\textbf{Table \thetable.} Level contributions: $v=8,\ldots,15$.\par\medskip
\noindent $C_{vN}$ is the sensitivity to the dimensionless atomic remainder, in Hz; $T_{vN}$ is the radiative level update in Hz at $\delta G_{\rm eff}=-30.21424197785914$. For any two listed levels of the same ion, $\Delta\nu=T_{\rm upper}-T_{\rm lower}$ and $c=C_{\rm upper}-C_{\rm lower}$. The CSV gives the separate one- and two-loop components. Printed rounding introduces at most 0.001 Hz in an upper-minus-lower update. These values are not complete level energies.
\par\medskip
\begin{center}\begingroup\fontsize{9}{10.3}\selectfont
\setlength{\tabcolsep}{6pt}\renewcommand{\arraystretch}{1.0}
\begin{tabular}{rrrrrrrr}\toprule
&&\multicolumn{2}{c}{H$_2^+$}&\multicolumn{2}{c}{HD$^+$}&\multicolumn{2}{c}{D$_2^+$}\\
\cmidrule(lr){3-4}\cmidrule(lr){5-6}\cmidrule(lr){7-8}
$v$&$N$&$C_{vN}$&$T_{vN}$&$C_{vN}$&$T_{vN}$&$C_{vN}$&$T_{vN}$\\\midrule
8 & 0 & 109.944045 & -3341.569 & 112.118717 & -3411.887 & 115.019168 & -3505.321 \\
8 & 1 & 109.857138 & -3339.335 & 112.046999 & -3410.048 & 114.966027 & -3503.964 \\
8 & 2 & 109.684837 & -3334.900 & 111.904465 & -3406.391 & 114.860173 & -3501.258 \\
8 & 3 & 109.430107 & -3328.331 & 111.692887 & -3400.954 & 114.702453 & -3497.222 \\
8 & 4 & 109.097243 & -3319.723 & 111.414854 & -3393.795 & 114.494118 & -3491.884 \\
8 & 5 & 108.691709 & -3309.197 & 111.073700 & -3384.987 & 114.236793 & -3485.279 \\
\addlinespace[2pt]
9 & 0 & 108.232089 & -3286.044 & 110.444420 & -3357.733 & 113.457324 & -3455.033 \\
9 & 1 & 108.152613 & -3283.997 & 110.377631 & -3356.017 & 113.406966 & -3453.744 \\
9 & 2 & 107.995108 & -3279.935 & 110.244916 & -3352.605 & 113.306665 & -3451.176 \\
9 & 3 & 107.762407 & -3273.923 & 110.047980 & -3347.535 & 113.157239 & -3447.346 \\
9 & 4 & 107.458620 & -3266.051 & 109.789309 & -3340.860 & 112.959897 & -3442.281 \\
9 & 5 & 107.088976 & -3256.439 & 109.472107 & -3332.654 & 112.716210 & -3436.016 \\
\addlinespace[2pt]
10 & 0 & 106.697291 & -3236.223 & 108.908093 & -3307.937 & 111.992864 & -3407.771 \\
10 & 1 & 106.625184 & -3234.363 & 108.846157 & -3306.344 & 111.945237 & -3406.550 \\
10 & 2 & 106.482355 & -3230.676 & 108.723115 & -3303.175 & 111.850382 & -3404.117 \\
10 & 3 & 106.271521 & -3225.222 & 108.540604 & -3298.467 & 111.709092 & -3400.490 \\
10 & 4 & 105.996620 & -3218.091 & 108.301017 & -3292.274 & 111.522535 & -3395.693 \\
10 & 5 & 105.662669 & -3209.395 & 108.007434 & -3284.665 & 111.292232 & -3389.762 \\
\addlinespace[2pt]
11 & 0 & 105.335871 & -3192.084 & 107.506122 & -3262.440 & 110.623086 & -3363.471 \\
11 & 1 & 105.271134 & -3190.415 & 107.448990 & -3260.967 & 110.578145 & -3362.317 \\
11 & 2 & 105.142989 & -3187.106 & 107.335526 & -3258.041 & 110.488649 & -3360.018 \\
11 & 3 & 104.954049 & -3182.218 & 107.167306 & -3253.696 & 110.355366 & -3356.591 \\
11 & 4 & 104.708101 & -3175.837 & 106.946634 & -3247.985 & 110.179426 & -3352.060 \\
11 & 5 & 104.409982 & -3168.074 & 106.676476 & -3240.973 & 109.962300 & -3346.458 \\
\addlinespace[2pt]
12 & 0 & 104.145547 & -3153.654 & 106.235640 & -3221.209 & 109.345624 & -3322.084 \\
12 & 1 & 104.088249 & -3152.179 & 106.183292 & -3219.860 & 109.303334 & -3320.996 \\
12 & 2 & 103.974937 & -3149.258 & 106.079369 & -3217.178 & 109.219128 & -3318.830 \\
12 & 3 & 103.808131 & -3144.949 & 105.925390 & -3213.198 & 109.093750 & -3315.601 \\
12 & 4 & 103.591493 & -3139.337 & 105.723578 & -3207.971 & 108.928294 & -3311.333 \\
12 & 5 & 103.329705 & -3132.529 & 105.476796 & -3201.561 & 108.724183 & -3306.060 \\
\addlinespace[2pt]
13 & 0 & 103.125118 & -3120.984 & 105.094553 & -3184.246 & 108.158426 & -3283.572 \\
13 & 1 & 103.075399 & -3119.709 & 105.047005 & -3183.020 & 108.118762 & -3282.551 \\
13 & 2 & 102.977208 & -3117.187 & 104.952654 & -3180.586 & 108.039798 & -3280.517 \\
13 & 3 & 102.832994 & -3113.475 & 104.812971 & -3176.976 & 107.922253 & -3277.486 \\
13 & 4 & 102.646329 & -3108.656 & 104.630106 & -3172.241 & 107.767188 & -3273.481 \\
13 & 5 & 102.421792 & -3102.837 & 104.406835 & -3166.444 & 107.575983 & -3268.535 \\
\addlinespace[2pt]
14 & 0 & 102.275061 & -3094.141 & 104.081684 & -3151.574 & 107.059796 & -3247.915 \\
14 & 1 & 102.233169 & -3093.072 & 104.038980 & -3150.475 & 107.022744 & -3246.960 \\
14 & 2 & 102.150609 & -3090.964 & 103.954295 & -3148.293 & 106.948992 & -3245.059 \\
14 & 3 & 102.029786 & -3087.873 & 103.829053 & -3145.062 & 106.839238 & -3242.226 \\
14 & 4 & 101.874222 & -3083.879 & 103.665344 & -3140.829 & 106.694510 & -3238.485 \\
14 & 5 & 101.688457 & -3079.089 & 103.465862 & -3135.657 & 106.516149 & -3233.867 \\
\addlinespace[2pt]
15 & 0 & 101.597274 & -3073.145 & 103.196209 & -3123.227 & 106.048302 & -3215.101 \\
15 & 1 & 101.563567 & -3072.292 & 103.158431 & -3122.257 & 106.013857 & -3214.213 \\
15 & 2 & 101.497373 & -3070.613 & 103.083580 & -3120.335 & 105.945309 & -3212.445 \\
15 & 3 & 101.401108 & -3068.165 & 102.973046 & -3117.492 & 105.843335 & -3209.812 \\
15 & 4 & 101.278325 & -3065.030 & 102.828872 & -3113.776 & 105.708936 & -3206.337 \\
15 & 5 & 101.133659 & -3061.315 & 102.653697 & -3109.248 & 105.543414 & -3202.049 \\
\bottomrule\end{tabular}\endgroup\end{center}